\documentclass[11pt,a4paper]{article}
\usepackage[utf8]{inputenc}\usepackage[T1]{fontenc}
\usepackage{amsmath,amssymb,bm,graphicx,booktabs}
\usepackage[margin=2.4cm]{geometry}
\usepackage[hidelinks]{hyperref}
\usepackage{xcolor}
\newif\ifdraftnotes \draftnotesfalse

\newcommand{\adag}{\hat a^{\dagger}}
\title{\bfseries Braiding eigenvalues around a third-order exceptional point on superconducting quantum computers}
\author{Karol Bartkiewicz$^{1,*}$, Adam Miranowicz$^{1}$,\\
Andrzej Gnatowski$^{2}$, Krzysztof \'Swi\k{e}cicki$^{3}$, Jaros\l aw Rudy$^{2}$\\[4pt]
\small $^1$Institute of Spintronics and Quantum Information, Faculty of Physics and Astronomy,\\
\small Adam Mickiewicz University, 61-614 Pozna\'n, Poland\\
\small $^2$Department of Control and Quantum Computing,\\ \small Wroc\l aw University of Science and Technology, Wroc\l aw, Poland\\
\small $^3$Department of Computer Engineering,\\ \small Wroc\l aw University of Science and Technology, Wroc\l aw, Poland\\
\\[-6pt]
\small $^*$Corresponding author: K.B.\\ \small \texttt{karol.bartkiewicz@amu.edu.pl}, ORCID 0000-0002-5355-7756}
\date{}

\begin{document}
\maketitle
\vspace{-1.2em}

\begin{abstract}
\noindent Exceptional points (EPs) are degeneracies of non-Hermitian systems where eigenvalues and eigenvectors coalesce. Their hallmark is topological: Encircle an EP and the eigenvalues are permuted, in a way fixed solely by the topology of the loop. Such braids have so far been measured in purpose-built devices and, more recently, simulated digitally on a superconducting processor. Unfortunately, braids of this kind are very difficult to realize on a gate-based processor, since it has neither native non-reciprocal couplings nor controlled loss. Here we show that both can be programmed by letting the modes interact with ancilla qubits, which are reset in the middle of the circuit. With this tool, we implement a non-reciprocal ring of three bosonic modes and sweep the phase of its feedback link around a third-order EP on two superconducting quantum processors: the five-qubit IQM Spark processor Odra and the 156-qubit IBM Heron processor. Our experimental results confirm the predictions of our noise model. We note the braid does not always survive: it disappears (i)~when the circuit is long compared with the coherence time, and (ii)~at short steps, where the reconstruction amplifies noise until it swamps the signal.
\end{abstract}

\section*{Introduction}

Resonance frequencies of a lossy system can be braided around one another. Steering parameters around a non-Hermitian degeneracy, an exceptional point (EP) where eigenvalues and eigenvectors coalesce~\cite{Heiss2012,Berry2004,ElGanainy2018,Miri2019}, returns the spectrum to itself with the frequencies relabeled, along a path set by the topology of the loop rather than by fine-tuned parameters~\cite{Dembowski2001,Doppler2016,Xu2016,Bergholtz2021}. The permutation of the eigenvalues after one loop is called the monodromy. For two modes it is a transposition, while two-band spectra braid with arbitrary braid degree~\cite{Wang2021} and higher-order EPs entangle three or more eigenvalues~\cite{Demange2012}.

The topology of loops around several EPs has been resolved through knots and the phase winding of the discriminant~\cite{Patil2022,Guria2024}. In superconducting circuits, the topological invariant of an EP$_3$ has been measured in a three-mode device~\cite{Han2024EP3}, and eigenvalue braiding near an EP$_3$ together with chiral state transfer on a processor~\cite{Zhang2025}. Encircling exceptional curves has been proposed for a programmable multimode switch~\cite{Arkhipov2023}, and single dissipative transmons have been taken through Hamiltonian and Liouvillian EPs~\cite{Naghiloo2019,Abbasi2022,Chen2022}. In these experiments the non-Hermiticity belongs to a purpose-built device or to a continuously driven and dissipating qubit.

The permutation is a discrete invariant of the loop, which makes encircling an EP attractive for asymmetric mode switching and topological energy transfer~\cite{Doppler2016,Xu2016,Arkhipov2023}. The non-reciprocity that creates the EP also underlies point-gap topology. The winding of the complex spectrum of a ring under a threading flux~\cite{HatanoNelson1996} is the topological origin of the non-Hermitian skin effect~\cite{Okuma2020,ZhangYangFang2020}, and in driven-dissipative cavity arrays a nonzero winding coincides with directional amplification whose gain grows exponentially with the number of modes~\cite{Wanjura2020}. Higher-order EPs respond as the $N$th root of a perturbation, which has been proposed and tested for sensing~\cite{Wiersig2014,Hodaei2017}, although noise limits this enhancement and non-reciprocity relaxes the limits~\cite{LauClerk2018}.

Each of these directions uses a topological function of a non-Hermitian generator, such as the permutation, the winding or the order of the degeneracy enclosed by a loop. In this work we ask whether a processor can be used as a primitive for evaluating such functions, i.e., the generator is programmed and the function is read out as a discrete output that survives a uniform damping of the signal.

In gate-based quantum processors the dissipation can be programmed by repeated interactions with fresh ancillas, which replace a reservoir in the collision-model picture~\cite{Ciccarello2022}. Ref.~\cite{Cattaneo2023} used this idea to simulate collective dissipators on noisy IBM hardware. The skin effect~\cite{Shen2025} and interacting edge bursts~\cite{Koh2026} have been simulated on IBM devices. Other gate-based experiments reconstructed Liouvillian EPs by process tomography~\cite{Abo2024} and prepared braided non-Hermitian bands by block encoding with post-selection on \emph{ibm\_marrakesh}~\cite{Ng2026}. Periodically reset auxiliary qubits have served as an engineered reservoir for many-body state preparation~\cite{Mi2024}.

The closest experiment is that of Ref.~\cite{Zhang2025}, where one transmon of a processor and its readout resonator form a three-level system near an EP$_3$. There the couplings are reciprocal and the only loss is the natural decay of the resonator, while the eigenvalues are computed from a Hamiltonian fitted to the measured populations. Our approach is fundamentally different from earlier works~\cite{Zhang2025,Ng2026} in various respects, including: (i)~we programmed the non-reciprocity and loss by mid-circuit resets, so they are neither inherited from the device nor obtained by post-selected block encoding; (ii)~we reconstructed the spectra from measured first moments, contrary to the standard reconstruction from a fitted Hamiltonian or an encoded matrix; and (iii)~finally, and perhaps most importantly, we tested the class against a control with the same gates on two different platforms. We note that the class itself does not certify the non-reciprocity, because reciprocal rings with complex couplings can also braid (see Discussion).

The theory for the ring follows from known braid monodromy (Supplementary Sections~S1 and S2). Closing a unidirectional cascade of $N$ bosonic modes with one feedback link activates an $N$-cycle monodromy through an $A_{N-1}$ branch point, i.e., a point where all $N$ eigenvalues meet, and any permutation $\sigma\in S_N$ follows by one ring per cycle of $\sigma$ (Supplementary Sections~S10 and S11). Its implementation on a processor needs non-reciprocal couplings, conventionally supplied by circulators or by engineered reservoirs in dedicated circuits~\cite{MetelmannClerk2015,Fang2017}, and a readout that survives the decoherence of a noisy device.

Here we address both for $N=3$. (i)~A mid-circuit reset, realized on both platforms by a measurement and conditional feedback~\cite{Riste2012}, supplies the dissipation of a cascaded Lindbladian~\cite{Gardiner1993,Carmichael1993,MetelmannClerk2015}, and one pulse skeleton of 32 CZ gates on Odra and 31 on the IBM chip serves all loop phases. (ii)~We measure the three-cycle monodromy on the IQM Spark processor ``Odra'' against a detuned control and a noise-model prediction. (iii)~We explain why our first runs on Odra did not recover the braid and why short steps destroy it on both processors. (iv)~We obtain pooled results consistent with it in two runs on an IBM Heron processor, where 13 or 14 copies of the circuit run simultaneously on disjoint parts of one chip. (v)~A repetition of the Odra run 40 days later reproduces the three-cycle, while dynamical decoupling scrambles it. We also tested a competing return path, which should turn the same loop into a transposition, but this switch was not recovered on Odra (Supplementary Section~S14). We measure only $N=3$ and do not reconstruct the spectra quantitatively, so programmability over $S_N$ follows here only from theory and simulation.

\section*{Results}

\subsection*{Feedback ring}

The ring of $N$ modes has, in units of the cascade coupling $\varepsilon$, the drift matrix
\begin{equation}
M^{(N)}_{\rm ring}(\bm\alpha,c)=\begin{pmatrix}\alpha_0&1&&0\\&\alpha_1&\ddots&\\&&\ddots&1\\
c&&&\alpha_{N-1}\end{pmatrix},\qquad c=|c|e^{i\theta},
\label{eq:Mring}
\end{equation}
 a unidirectional cascade ($\hat a_{k+1}\!\to\!\hat a_k$) closed by the feedback $c$ ($\hat a_0\!\to\!\hat a_{N-1}$), with modes numbered from 0 throughout. $M$ generates the evolution of the mode amplitudes, $d\langle\hat{\bm a}\rangle/dt=M\langle\hat{\bm a}\rangle$. Equation~(\ref{eq:Mring}) omits the damping of the modes, which in the ideal circuit with $|c|=\varepsilon$ is the same for all modes and only shifts every eigenvalue (Methods), whereas on the devices it differs between qubits (calibration data in Methods). At $\bm\alpha=0$ its characteristic polynomial is $\chi=\lambda^N-c$ and the eigenvalues are $\lambda_k=|c|^{1/N}e^{i(\theta+2\pi k)/N}$. Sweeping $\theta$ from $0$ to $2\pi$ rotates this equilateral configuration by $2\pi/N$ and permutes the labels cyclically, while the gap $\delta_{\min}=2|c|^{1/N}\sin(\pi/N)$ stays constant. In the complex-$c$ plane the loop encircles the EP$_N$ at $c=0$ without touching a degeneracy~\cite{Heiss2012,Dembowski2001}. Without feedback the matrix is triangular and every loop returns each eigenvalue to itself. This means that the feedback link alone activates the braid (Supplementary Theorem~S1). The ring is the unidirectional limit of the Hatano--Nelson ring~\cite{HatanoNelson1996}, with $\theta$ as a flux, and its limit $c=0$ is the open chain, whose drift matrix is a single Jordan block, i.e., the EP$_N$ itself. The $N$-cycle means that the $N$ eigenvalues trace one closed curve that winds once around every point inside it, the point-gap winding of the periodic ring~\cite{Okuma2020,ZhangYangFang2020}. With detunings $\bm\alpha\neq0$ the same loop gives the $N$-cycle if and only if all critical values of $\prod_k(\lambda-\alpha_k)$ lie inside the circle $|c|$, and otherwise a type with more cycles (Supplementary Lemma~S1: $N-K$ cycles, where $K$ is the number of critical values inside the circle). For $N=3$, frequency detunings of $(-2,0,+2)\,\varepsilon$, applied as virtual $z$ rotations, give $\bm\alpha=(2i,0,-2i)\,\varepsilon$ and put both critical values ($|v|\approx3.1$) outside $|c|=\varepsilon$, so the loop returns the identity. We use this detuned loop as the control, with the same circuit and depth as the target. We set $|c|=\varepsilon$, for which the radius $|c|^{1/N}$ of the eigenvalue polygon is $\varepsilon$ in these units.

The monodromy class is discrete and has no continuous error. It survives deformations of the loop and perturbations that do not close the gap, including a uniform damping of all amplitudes, and changes only by a jump when a degeneracy is crossed. It also requires non-Hermiticity, since along a loop that avoids degeneracies the real eigenvalues of a Hermitian generator keep their order and the monodromy is always the identity. The braid is thus a topological property of an engineered open system, which we read from its spectrum.

\subsection*{Digital-dissipative circuit}

\begin{figure}[!tbp]\centering
\includegraphics[width=\linewidth]{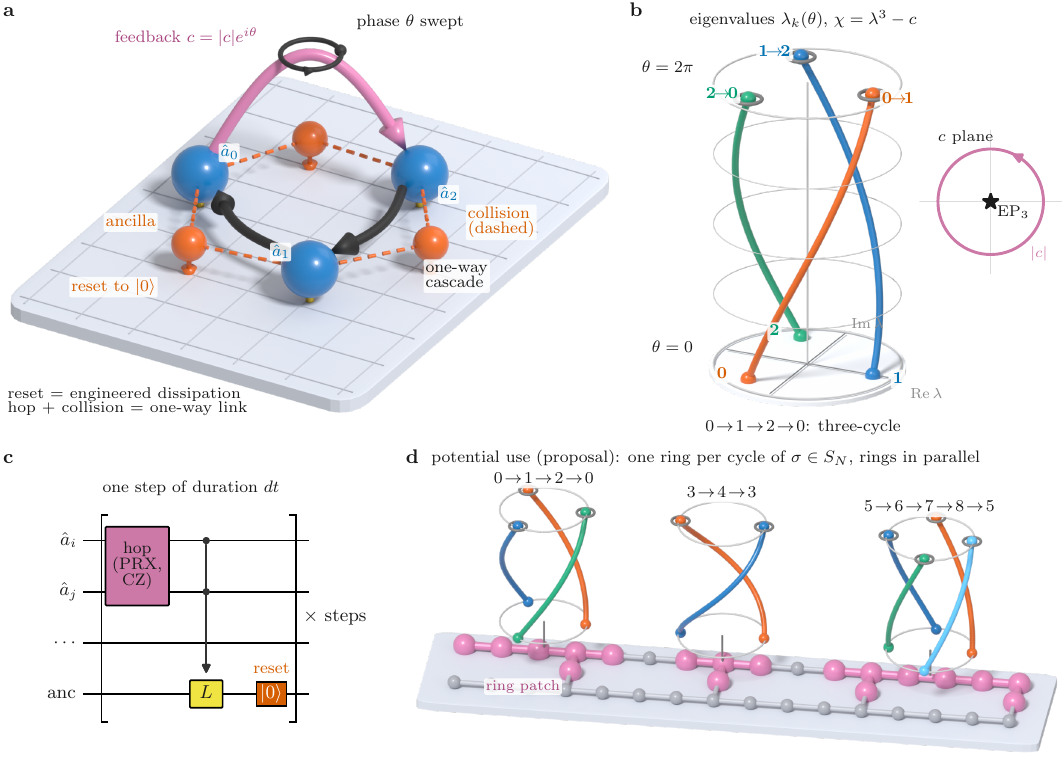}
\caption{\textbf{Concept: a reset-engineered non-reciprocal ring and the braid it produces.}
(a)~Three mode qubits $\hat a_0,\hat a_1,\hat a_2$ (blue) on a processor, coupled by the one-way cascade $\hat a_2\to\hat a_1\to\hat a_0$ (black) and closed by the feedback link $c=|c|e^{i\theta}$ (purple), whose phase $\theta$ is swept. Each one-way link is a coherent hop plus a collision (dashed) with an ancilla (vermillion), and one ancilla is reset to $\lvert0\rangle$ and reused within each step; the reset supplies the dissipation.
(b)~Computed eigenvalues $\lambda_k(\theta)$ of the ring (common shift removed) in the complex plane, with $\theta$ as height. Bold numbers label the positions of the spectrum at $\theta=0$, gray rings repeat them at $\theta=2\pi$, and $k\to j$ gives the position $j$ reached by the branch that starts at $k$: the loop is the three-cycle $0\to1\to2\to0$. Inset: in the plane of $c$ the loop encircles the EP$_3$ at $c=0$.
(c)~One step: coherent hop, collision with the jump operator $L$, and reset of the ancilla.
(d)~Potential use (proposal, not demonstrated here): one ring per cycle, taken around one common loop of the feedback phases, realizes any permutation $\sigma\in S_N$ (Supplementary Corollary~S1 and Supplementary Section~S11), and the rings can run in parallel on disjoint patches of one chip with a shared phase, as the copies of Fig.~\ref{fig:aachen} do. Shown on the heavy-hex lattice of \texttt{ibm\_aachen} for $\sigma$ with the cycles $0\to1\to2\to0$, $3\to4\to3$ and $5\to6\to7\to8\to5$; braids computed from $\lambda^N=c$.}
\label{fig:mechanism}
\end{figure}

The non-reciprocity of equation~\eqref{eq:Mring} makes $M$ non-normal and creates the EP$_N$. We synthesize it from cascaded quantum systems~\cite{Gardiner1993,Carmichael1993}, in which a one-way coupling $i\!\to\!j$ arises from the interference of a coherent term with a collective dissipator $L=\sqrt g(\hat a_i+e^{i\phi}\hat a_j)$ that drains a shared bath~\cite{MetelmannClerk2015}. We implement the dissipator by a collision, in which a short entangling gate couples the mode pair to an ancilla and a mid-circuit \texttt{reset} of the ancilla dumps the ``jumped'' excitation, which enacts $\mathcal D[L]\,dt$ to leading order~\cite{Ciccarello2022,Combes2017}. One step comprises a coherent hop per bond, one collision per bond, and the resets (Fig.~\ref{fig:mechanism}). We sweep only the feedback phase $\theta$, i.e., the phase of the feedback bond.

\begin{figure}[!tbp]\centering
\includegraphics[width=\linewidth]{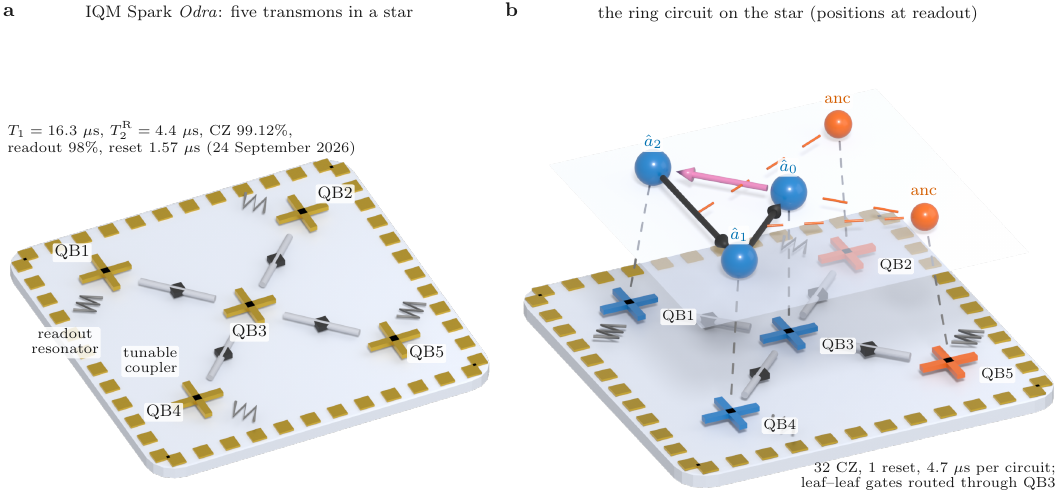}
\caption{\textbf{The IQM Spark processor Odra and the placement of the ring.}
(a)~Five transmon qubits in a star: the central qubit QB3 couples to QB1, QB2, QB4 and QB5 through tunable couplers, and each qubit has its own readout resonator (schematic, not to scale). Calibration of 24 September 2026, used for the noise-model prediction.
(b)~The ring circuit above the chip: mode qubits $\hat a_0,\hat a_1,\hat a_2$ (blue), ancillas (vermillion), cascade (black), feedback link (purple) and collisions (dashed). Dashed vertical lines give the physical qubit of each logical qubit at readout, taken from the final layout of the compiled circuit recorded at run time, $[2,3,0,4,1]$ (logical to physical, QB$n$ = physical $n-1$). A star has no coupler between leaf qubits, so the compiler routes these gates through QB3, and the positions during a step differ from those at readout.}
\label{fig:spark}
\end{figure}

The circuit never leaves the subspace spanned by the vacuum and single excitations of the three ring qubits, because hopping and collisions conserve the excitation number and the reset removes it. The collisions are the most expensive part of the circuit. On this subspace each of them equals a Givens rotation on the pair, a partial exchange with the ancilla, and the inverse Givens rotation, which we verify numerically to about $10^{-15}$ before every run (Methods). The circuit then needs 32 CZ gates on the five-qubit star of Odra (Fig.~\ref{fig:spark}) and 31 on a six-qubit heavy-hex patch of the IBM chip, with one reset per step, against about 110 CZ for generic synthesis of the collisions. The loop phase acts on one bond only, as an exact frame rotation of one ring qubit, $U(\theta)=R_{z,2}(\theta)\,U(0)\,R_{z,2}(-\theta)$ (in time order, $R_{z,2}(a)$ before and $R_{z,2}(-a)$ after the gate, with $a=-\theta$). This allows us to compile each circuit once with a symbolic angle and bind it for every phase, so that all phases run the same two-qubit gates and $\theta$ costs only virtual $z$ rotations.

\subsection*{Monodromy versus a SWAP network}

One may ask whether two SWAP gates, which also permute three modes, would give the same result. A SWAP network acts on the state, i.e., it moves the contents of one qubit to another, and every gate error lowers the fidelity of the moved state. In our case no state is moved. The circuits at $\theta=0$ and $\theta=2\pi$ are identical gate for gate, since the virtual $z$ angles differ by $2\pi$ and cancel in pairs, and the drift matrix is also the same, $M(2\pi)=M(0)$. Only the labelling of its eigenvalues changes, and it can be followed only by continuity along $\theta$. Thus, the permutation is a property of the loop, not of any gate. In particular, the routing gates inserted by the compiler cannot produce the three-cycle, since they are the same at every phase and in the control, which returns the identity. For moving quantum states, on the other hand, a SWAP network is better, since along a slow loop every input relaxes onto the dominant branch and the braid does not transfer states by itself (Supplementary Section~S8). Routing of states would need compensating detunings, and in Refs.~\cite{Doppler2016,Xu2016} dynamical encircling turns this obstruction into chiral mode switching with an output fixed by the direction of the loop.

\subsection*{Readout and noise-model predictions}

To read the braid we need the eigenvalues of the drift matrix at each phase. Since the drift matrix governs the mean mode amplitudes, we can obtain it from first moments. To this end we prepare $(\lvert\mathrm{vac}\rangle+\lvert 1_k\rangle)/\sqrt2$ on ring qubit $k$, which gives mode $k$ a nonzero mean amplitude, run one step of duration $dt$, and measure $X$ and $Y$ on ring qubit $i$. The two expectation values give the real and imaginary parts of the amplitude that has reached mode $i$, i.e., the matrix element $[e^{M\,dt}]_{ik}=2\langle\hat a_i\rangle$. In this measurement all other ring qubits and the ancillas are post-selected on $\lvert0\rangle$, which removes shots in which a hardware error took the state out of the one-excitation subspace (Supplementary Section~S12). For $N=3$ this requires 18 settings per phase. The logarithm of the measured matrix then gives the drift matrix, $M=dt^{-1}\log(e^{M\,dt})$. Finally, we pair the eigenvalues of $M(\theta)$ at adjacent phases by linear sum assignment, i.e., so that the total distance between paired eigenvalues is minimal, and compose these pairings around the closed orbit. The result is the permutation and its cycle type (Methods). Note that the circuit runs a single step, so we measure the one-step map $A$ of the circuit rather than a continuous evolution, and the class concerns $M=dt^{-1}\log A$. Thus, $dt$ is a parameter of the gates in units of $1/\varepsilon$ rather than a hardware time. The main runs use $dt=0.5$.

All statistics are bootstrap frequencies, i.e., the fraction of resamples of the measured counts, with reconstruction and tracking repeated, that return the stated class, and they reflect shot noise only. As a reference for the bias of the estimator we use a shuffled-phase null, in which every resample permutes the order of the phases before tracking. For Aachen, pooling adds the counts of all copies of one configuration setting by setting before the reconstruction. For both devices we compare the data with a noise-model simulation based on the device calibration (Methods). On Aachen a run is successful if the pooled target returns the three-cycle and the pooled control the identity, each with a bootstrap frequency of at least 0.95.

\subsection*{Compilation and step size}

\begin{figure}[!tbp]\centering
\includegraphics[width=\linewidth]{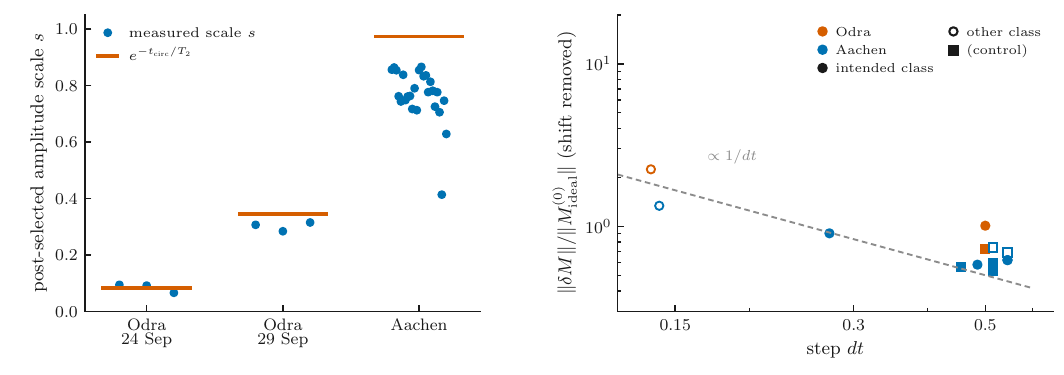}
\caption{\textbf{Reconstruction error and step size.}
(a)~Post-selected amplitude scale $s$ (best-fit factor between measured and ideal $e^{M\,dt}$) for each configuration, against $e^{-t_{\rm circ}/T_2}$ (orange). The Odra runs of 24 and 29 September have $t_{\rm circ}\approx11~\mu$s and $4.7~\mu$s. Aachen: $6.5~\mu$s with the median $T_2=236~\mu$s; faulty patches are excluded.
(b)~Relative generator error after removing the uniform shift against the step $dt$; filled markers: intended class returned, open markers: other class, squares: control. Dashed: $\propto1/dt$ guide.}
\label{fig:fail}
\end{figure}

Our first Odra runs did not recover the braid, and their diagnosis fixed the compilation and the step size used below. We started with the generic compilation (about 110 CZ per circuit, recompiled for every phase), which in the run of 24 September gave a three-cycle in only 10\% of resamples at $dt=0.15$. Moreover, the target and control residuals were correlated across phases ($r=0.85$), which points to an error of the compiled pulses. The post-selected amplitudes fell to $s=0.09$ of their ideal value. That circuit lasted about 11~$\mu$s (with the operation times of Odra) against a calibrated $T_2$ of $4.4~\mu$s, and the decay factor $e^{-t/T_2}=0.08$ is close to the observed $s$. The circuit of 29 September lasts 4.7~$\mu$s ($32$ CZ, one reset, one readout), with $e^{-t/T_2}=0.34$ against a measured $s=0.31$ (Fig.~\ref{fig:fail}a). With the fixed skeleton the correlation of target and control residuals drops from $0.85$ to $0.01$.

To first order, decoherence damps all measured coherences by one factor, which enters the drift as a uniform complex shift that leaves every eigenvalue difference unchanged. The factor is not exactly uniform, however. Fitted separately for each readout mode, $s$ ranges from 0.24 to 0.42 on Odra and from 0.82 to 0.93 on Aachen (target, $dt=0.5$), and this non-uniform part adds to the error of the generator. A device model of Odra with the calibrated decoherence and reset errors of each qubit and coherent phase errors of the CZ gates, fitted to the $1.03\times10^7$ shots of the repeat of 8 November without DD (Supplementary Section~S15), gives a similar spread of the mode scales (factor 1.7, against 1.3 in that run) and returns both classes. It reproduces the eigenvalue displacement of the target (mean $0.85\,\varepsilon$ and maximum $1.06\,\varepsilon$, against $0.79\,\varepsilon$ and $1.14\,\varepsilon$ measured), so in the model, as in the data, the class survives displacements above $\delta_{\min}/2$. The relevant error is what remains after the uniform shift is removed, and relative to the norm of the ideal traceless generator it is 1.0 at $dt=0.5$ and 2.2 at $dt=0.15$ (Fig.~\ref{fig:fail}b). The step size matters too. Taking the logarithm amplifies a noise floor in the measured amplitudes by $1/dt$, whereas the eigenvalue separation per step grows with $dt$. In our circuit the cost does not depend on $dt$, so a longer step improves this ratio for free. The limit is set by the discretization error of one step and, at still longer steps, by the branch of the logarithm. With $dt=0.5$ and the largest detuning $2\varepsilon$ we stay at $|\mathrm{Im}\,\lambda|\,dt\le1.1<\pi$. A noiseless simulation of the circuit returns the three-cycle for all $dt$ from 0.1 to 1.0, while the control returns the identity only below $dt=0.8$.

\subsection*{Three-cycle monodromy on IQM Spark}

\begin{figure}[!tbp]\centering
\includegraphics[width=\linewidth]{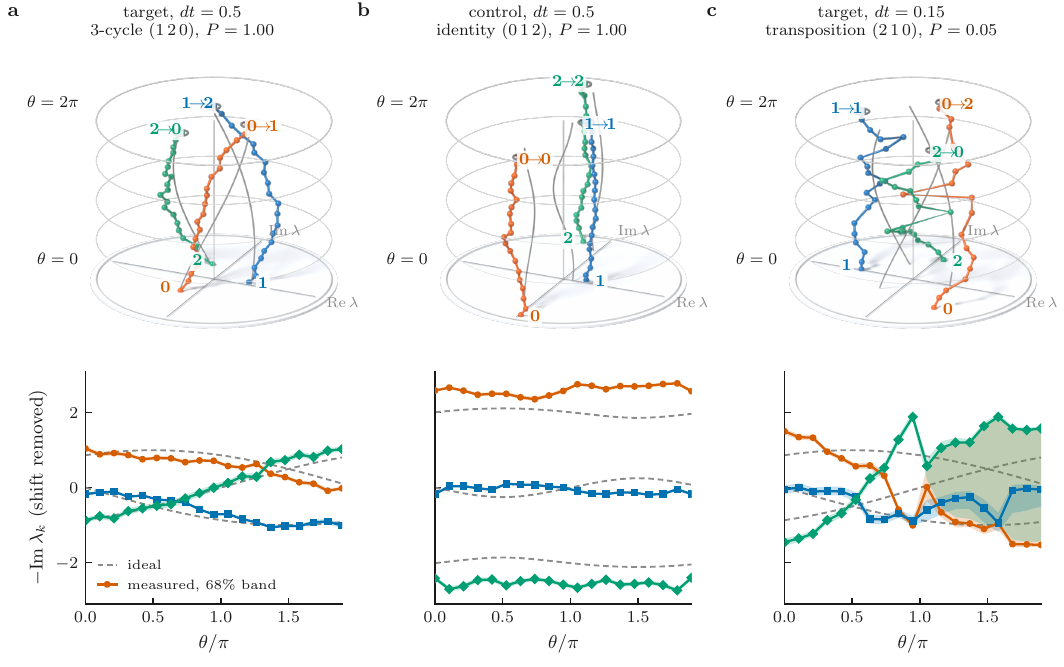}
\caption{\textbf{Spectral braid on IQM Spark (Odra).} Top: measured eigenvalues $\lambda_k(\theta)$ (points; common shift removed) in the complex plane with $\theta$ as height, and the ideal braid (gray). Bold numbers label positions at $\theta=0$, gray rings repeat them at $\theta=2\pi$, and $k\to j$ gives the position reached after one loop. Bottom: tracked mode frequencies $-\mathrm{Im}\,\lambda_k(\theta)$ for the 19 feedback phases, measured (points, 68\% bootstrap bands) and ideal (dashed). (a)~Target, $dt=0.5$: three-cycle $(1\,2\,0)$. (b)~Control with detunings $(-2,0,2)\,\varepsilon$, $dt=0.5$: identity. (c)~Target at $dt=0.15$: the tracking returns a transposition, as the noise model indicated. $P$ is the bootstrap frequency of the intended class.}
\label{fig:odra}
\end{figure}

On Odra we ran 19 phases $\times$ 18 settings $\times$ $3\times10^4$ shots for three configurations on one day (Methods). For the target at $dt=0.5$ we expect the three mode frequencies to braid into a three-cycle, i.e., after one orbit the set of frequencies returns to itself, but each label moves by one slot. This is what we observe (Fig.~\ref{fig:odra}a). After one orbit eigenvalue $k$ ends at the starting point of eigenvalue $\sigma(k)$, and in the one-line notation $(\sigma(0)\,\sigma(1)\,\sigma(2))$ we obtain $(1\,2\,0)$, the ideal permutation, in 100\% of 500 bootstrap resamples (Methods).

A three-cycle alone does not show that it comes from the loop, since a faulty circuit could also mix the modes. In order to exclude this, we measured a control with detunings $(-2,0,+2)\,\varepsilon$ on the three ring qubits. For these detunings the critical values lie outside the circle $|c|$, and by Supplementary Lemma~S1 the same loop should return the identity. Since the control uses the same 32 CZ and one reset as the target and differs only by the virtual $z$ rotations of the detunings, it is exposed to the same noise (mean depth over the phases 71.2, against 71.5 for the target). It returns the identity in 100\% of resamples (Fig.~\ref{fig:odra}b).

The tracking itself favours the three-cycle. If we shuffle the order of the phases before tracking, the loop is destroyed, but the measured spectra stay the same. Even then the target data give the three-cycle in 48\% of resamples. Thus, the reference value for the target is 48\%. The reason is the threefold symmetry of the ring spectrum. At every phase the ideal eigenvalues form an equilateral triangle, so pairing any two phases shifts the labels only cyclically, and the shuffled ideal data give the three-cycle in 65\% of resamples. Mode-dependent frequency shifts break this symmetry, which explains the lower null of 12\% on 8 November (Methods). In the device model of Supplementary Section~S15 the phase errors of the gates reproduce the shift of mode 2 and most of that of mode 1, but not that of mode 0, and its null of 30\% lies between the ideal and the measured value (point estimates, Supplementary Table~S3). For the control the shuffled data still return the identity (100\%). Therefore, the control can be used to exclude a spurious braid produced by the circuit, but not a bias of the tracking toward the three-cycle. Reversing the orientation of the loop does not test this bias either. Our phases are symmetric, $\{-\theta_k\}=\{\theta_k\}$, and every phase is a separate circuit, so a run with $\theta\to-\theta$ consists of the same circuits and differs from ours only in the order in which the tracking visits them. Matching the eigenvalues of neighbouring phases is symmetric, so the reversed order always gives the inverse permutation, $(2\,0\,1)$ for the target, and it does so also for every shuffled order. A tracking artefact therefore flips with the orientation as well, and a reversed run would only repeat the measurement. A scan of the detunings $t\,(2i,0,-2i)\varepsilon$ from $t=0$ (target) to $t=1$ (control) would change the ideal class at $t\approx0.68$, where the loop crosses a critical value (Lemma~S1). Near this point the gap closes, and $\delta_{\min}/2$ falls below the mean eigenvalue displacement we measured for $0.5<t<0.85$ on Odra and $0.62<t<0.74$ on ibm\_aachen. Such a scan would resolve the two ends, which we measured, but not the position of the jump. Its point $t=0.5$, however, is resolvable on ibm\_aachen ($\delta_{\min}/2=0.56\,\varepsilon$), and there the detunings break the threefold symmetry, so that the shuffled ideal data give the three-cycle in only 31\% of resamples. We measured this point on 7 December 2026 with three copies, next to one target and one control copy, after a probe of the couplers and with the prediction registered before the run. All three copies return the three-cycle $(1\,2\,0)$ (0.90, 0.72 and 0.54 individually, 95.6\% pooled, null 43\%, predicted 47\%), with a mean eigenvalue displacement of $0.41\,\varepsilon$. In a permutation test, in which we tracked the same pooled counts in 1000 random orders of the phases, no order reached the frequency of the measured order (largest 93\%, mean 43\%), which gives $p\approx0.001$ (Supplementary Section~S16). The target copy of this session returns the three-cycle (97.4\%), whereas the single control copy returns a transposition, with the identity in 46\% of resamples. This is within the scatter of single control copies that we registered before the run, since the model gave the identity for one control copy in 70\% of simulated runs, with a mean bootstrap frequency of 59\%, and in run 1 four of the eight control copies also missed it. Its second ancilla reads $1$ with probability 0.11 and its amplitude scale is 0.81, as on the other copies of this session, so the copy is not faulty by our criterion (Supplementary Table~S4).

We compare these outcomes with a noise model based on the calibration of 24 September (Table~\ref{tab:odra}). The model gave the three-cycle for the target at $dt=0.5$, the identity for the control and a failure at $dt=0.15$. The first two predictions agree with the data. At $dt=0.15$ the hardware also fails, and the failure is stronger than in the model. The three-cycle appears in only 5\% of resamples, well below the 23\% predicted by the model (95\% interval 20--27\%), and the transposition dominates in 76\% of resamples, while the model gave 47\%. Thus, our noise model can be used to predict the class in all three configurations, but not how often it appears.

\begin{table}[t]\centering\small
\caption{\textbf{Noise-model prediction and Odra result.} Bootstrap frequencies of the intended class (target: three-cycle, control: identity); the prediction uses a noise model with the Odra calibration of 24 September 2026; the data were taken on 29 September 2026. The 95\% interval of the prediction for the target at $dt=0.15$ is 0.20--0.27.}
\label{tab:odra}
\begin{tabular}{llccc}
\toprule
configuration & intended class & predicted & measured & class returned\\\midrule
target, $dt=0.5$ & three-cycle & 1.00 & 1.00 & three-cycle\\
control, $dt=0.5$ & identity & 1.00 & 1.00 & identity\\
target, $dt=0.15$ & three-cycle & 0.23 & 0.05 & transposition\\\bottomrule
\end{tabular}
\end{table}

\subsection*{Multiplexed runs on IBM Heron}

On the IBM Heron processor \texttt{ibm\_aachen} the compiled circuit fits on six qubits of the heavy-hex lattice (31 CZ, 1 reset, 6.5~$\mu$s). This allows us to run a dozen or more disjoint copies of the circuit at once on its 156 qubits, with at least one unused qubit between them. In our experiment each copy had its own configuration, and all copies shared one feedback phase. In this way the target, the control and different step sizes are measured in the same shots and minutes (Methods). Run 1, on 3 October, used 14 copies, 300 shots per setting and copy, and 32~s of quantum time. Since it showed faulty copies, run 2, on 4 October, used 13 copies on the patches left after excluding the two faulty ones (12 of them the same as in run 1), 180 shots and 22~s.

\begin{figure}[!tbp]\centering
\includegraphics[width=\linewidth]{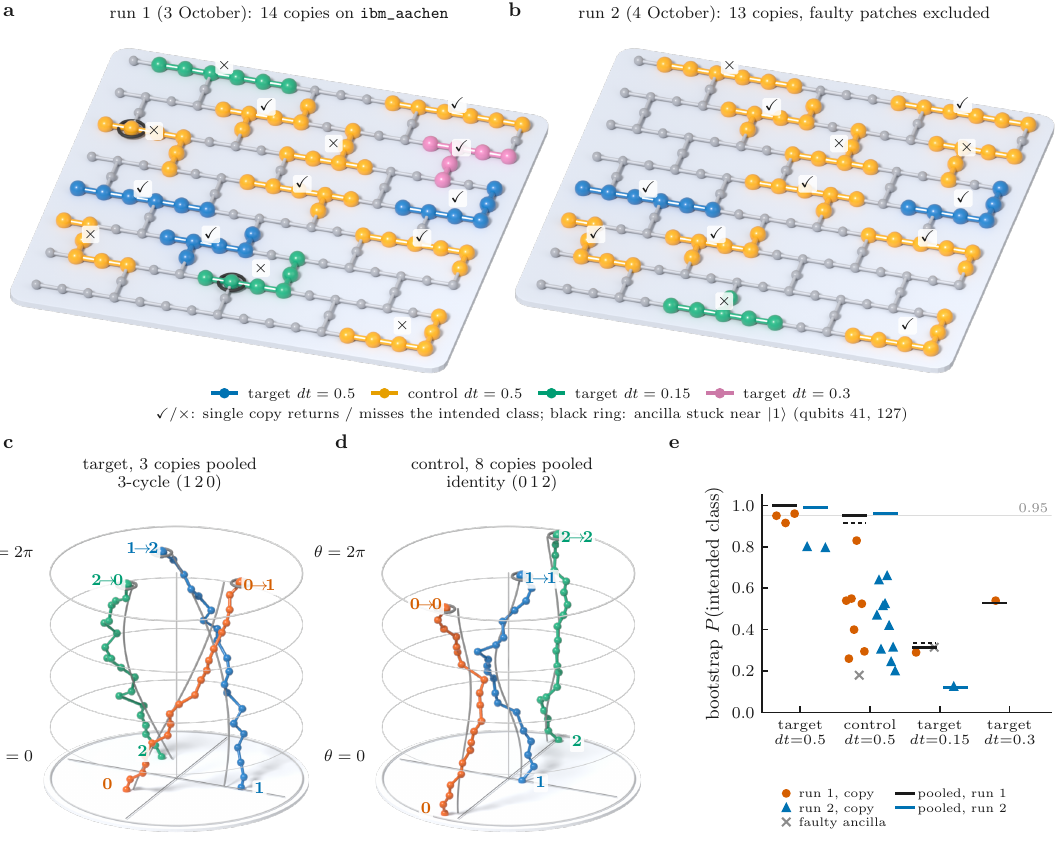}
\caption{\textbf{Runs on \texttt{ibm\_aachen} with simultaneous circuit copies.}
(a,b)~Placement of the copies on the 156-qubit heavy-hex lattice in run 1 and run 2, colored by configuration; marks: the single copy returns (\checkmark) or misses ($\times$) the intended class; black rings: ancillas stuck near $\lvert1\rangle$.
(c,d)~Pooled measured braids of run 1 for the target ($dt=0.5$, 3 copies) and the control ($dt=0.5$, 8 copies), drawn as in Fig.~\ref{fig:odra}; gray: ideal.
(e)~Bootstrap frequency of the intended class per copy (circles: run 1, triangles: run 2) and pooled per run (solid; dashed: run 1 without faulty copies). Crosses: copies whose second ancilla is stuck near $\lvert1\rangle$. Thin line: the success threshold $0.95$. Permutations in one-line notation.}
\label{fig:aachen}
\end{figure}

\textbf{Run 1.}
At $dt=0.5$ all three target copies return the three-cycle $(1\,2\,0)$, the same permutation as on Odra, with bootstrap frequencies of 0.95, 0.92 and 0.96 individually and 100\% pooled (Fig.~\ref{fig:aachen}). With all eight copies the pooled control returns the identity in 95\% of resamples, which meets the threshold of 0.95 (Table~\ref{tab:aachen}), and in 91\% without the faulty control copy. Individually 4 of the 8 control copies return the identity and the others a transposition or a three-cycle, while the model predicted 80\% of single copies to do so. The two faulty copies are identifiable from the data alone, since their second ancilla (logical qubit 4, used only by the second collision) reads $1$ with probability 0.71 and 0.93 (0.09 to 0.17 on the other copies), on physical qubits 41 and 127, which the calibration data do not flag. We also placed the control copies on lower-ranked parts of the chip, and thus placement and configuration are confounded. The results of every copy, without the fault criterion, are listed in Supplementary Table~S4.

\textbf{Run 2.}
We repeated the circuits on qubit sets that exclude every qubit of the two faulty copies, with the same fault criterion (marginal of the second ancilla above 0.5) and threshold (Methods). We used two target copies, ten control copies and one copy at $dt=0.15$, and no copy met the fault criterion. Both target copies return the three-cycle (0.80 and 0.80 individually, 98.9\% pooled). The pooled control returns the identity in 96\% of resamples, which meets the threshold, and 7 of the 10 copies do so individually. One copy (qubits 1 to 6) is degraded, with the second ancilla at 0.42 and an amplitude scale of 0.41, but it stays below the criterion and is included. Individually 11 of the 18 control copies of both runs return the identity, and pooling all of them gives 99.9\% (99.5\% without the faulty control copy of run 1). The model predicted that a pooled control with ten copies and 180 shots would pass the threshold in only 30\% of simulated runs (mean 0.89), which places the result in the upper part of the predicted distribution. Since the remaining quantum time (4~s) did not allow a further run, run 2 is the only repeat.

At $dt=0.15$, the step that failed on Odra, the three-cycle appears in 31\% of resamples in run 1 (two copies) and in 12\% in run 2 (one copy on new qubits), and the transposition is the most frequent class (about 50\% of resamples in both runs, although the point estimate of run 1 is the identity), even though $T_2$ is 50 times longer than on Odra. Thus, coherence time is not the only limit, and gate errors, readout and crosstalk between simultaneous copies enter the same $1/dt$ amplification (Fig.~\ref{fig:fail}b). One copy at $dt=0.3$ in run 1 returns the inverse orientation $(2\,0\,1)$ with the three-cycle at 53\%, but we do not interpret the orientation of one copy.

\begin{table}[t]\centering\footnotesize\setlength{\tabcolsep}{3pt}
\caption{\textbf{Noise-model predictions and Aachen results.} For each run: number of copies; $p_1$, the predicted probability that a single copy returns the intended class (point estimate); $p_{\rm pool}$, the predicted probability that the pooled analysis returns it with a bootstrap frequency of at least 0.95 (10 simulated runs with the device calibration of 3 October 2026 and 300 shots in run 1 and 180 shots in run 2); and the measured pooled bootstrap frequency of the intended class (3000 resamples). Run 1: all copies (without faulty copies in brackets). Class returned: most frequent class among the pooled resamples; for the target at $dt=0.15$ in run 1 the point estimate is the identity.}
\label{tab:aachen}
\begin{tabular}{lccccccccc}
\toprule
 & \multicolumn{4}{c}{run 1 (3 October)} & \multicolumn{4}{c}{run 2 (4 October)} & class\\
configuration & copies & $p_1$ & $p_{\rm pool}$ & measured & copies & $p_1$ & $p_{\rm pool}$ & measured & returned\\\midrule
target, $dt=0.5$ & 3 & 1.00 & 1.00 & 1.000 & 2 & 1.00 & 0.80 & 0.989 & three-cycle\\
control, $dt=0.5$ & 8 & 0.80 & 0.90 & 0.952 (0.913) & 10 & 0.66 & 0.30 & 0.962 & identity\\
target, $dt=0.15$ & 2 & 0.55 & 0.00 & 0.31 & 1 & 0.30 & 0.00 & 0.12 & transposition\\
target, $dt=0.3$ & 1 & 0.20 & 0.00 & 0.53 & -- & -- & -- & -- & three-cycle $(2\,0\,1)$\\\bottomrule
\end{tabular}
\end{table}

\subsection*{Dynamical decoupling on Odra}

Since the ring qubits idle for a substantial part of the circuit, idle dephasing may limit $s$. To test this we repeated the target and the control at $dt=0.5$ on 8 November, 40 days after the main run, with the same circuits and physical qubits. Each configuration was measured with and without dynamical decoupling (DD) in the idle windows, and we alternated the two versions phase by phase, so that calibration drift is common to both (Methods). One would expect DD to raise $s$, since the calibration of that morning gives $T_2^{\rm echo}/T_2^{\rm Ramsey}$ between 1.6 and 2.7 on the ring qubits, and for these values the model predicted a gain of 25 to 40\%. Before the run we decided to count a rise of more than 10\% in both configurations as an improvement. Without DD the run reproduces the result of 29 September, although with half the shots per setting. The target returns the three-cycle $(1\,2\,0)$ in 81\% of resamples (95\% interval 78--84\%), against 12\% for the shuffled-phase null, and the control returns the identity in 100\%. With DD, however, $s$ falls from 0.27 to 0.13 in the target and from 0.26 to 0.19 in the control. The control still returns the identity (100\%), but the target returns a transposition, with the three-cycle in 16\% of resamples. After the run we checked why. The swept link $0\to2$ should wind once with $\theta$, and the weight of the first Fourier component of the measured $[e^{M\,dt}]_{20}(\theta)$, 0.98 in the ideal circuit, falls from 0.70 without DD to 0.34 with DD (Methods). Thus, in this circuit DD lowers $s$ and scrambles the phase of the loop, and the run gives no evidence that idle dephasing limits $s$. On the same day, in the circuit with a competing return path, DD had the opposite effect (Supplementary Section~S14), so that its effect depends on the pulse schedule.

\section*{Discussion}

We have measured the cycle class of the eigenvalue monodromy around an EP$_3$ with reset-engineered dissipation on two superconducting processors of different architecture. We recover the class from reconstructions whose amplitudes are damped to about 31\% of the ideal on Odra, and from all three target patches of the Aachen chip (five copies in two runs). This robustness is empirical. At $dt=0.5$ the traceless error of the measured generators is 1.0 relative to the ideal generator (Fig.~\ref{fig:fail}b), i.e., at least $\varepsilon$, which exceeds $\delta_{\min}/2\approx0.87\,\varepsilon$, below which the Bauer--Fike bound of Supplementary Section~S1 guarantees the class. This bound is a worst case. For the target the eigenvalues of the measured traceless generator lie on average $0.58\,\varepsilon$ from the ideal ones on Odra (at most $0.88\,\varepsilon\approx\delta_{\min}/2$) and $0.31\,\varepsilon$ on Aachen (at most $0.47\,\varepsilon$), whereas the spectral norm of the error is $1.6\,\varepsilon$ and $0.7\,\varepsilon$, respectively. The class also does not survive short steps, where the failure is reproduced on both platforms, and the control fails without noise above $dt\approx0.8$, so the usable steps lie between about 0.3 and 0.8.

We measured one nontrivial class, the three-cycle, for $N=3$ and one control. Since the drift matrix is reconstructed only up to a large uniform damping, the data show that the class is preserved, but they do not measure the spectrum itself. Programmable permutations of $N=4$ and composed cycle types, which the feedback-ring theory predicts, are beyond the scope of this work, because they need a lower ratio of circuit duration to $T_2$ than Odra offers. A switch between two nontrivial classes through a competing return path was not recovered on Odra either (Supplementary Section~S14).

The bootstrap is sensitive only to shot noise, and it does not cover calibration drift, the choice of physical qubits or the order of the Odra runs (one hour per configuration). On Aachen the control is clean only after pooling, since only 11 of the 18 individual copies return the identity.

Our experiment shows that a gate-based processor can return a discrete property of a programmed generator, the cycle class of its monodromy, although for $N=3$ this class is easily computed classically (see below). Unlike the eigenvalues themselves, this output changes only when the loop crosses a degeneracy. In our experiment a static detuning switched this value between the three-cycle and the identity without changing the two-qubit gates of the compiled circuit, and thus the circuit also works as a switch of the permutation class. By Supplementary Lemma~S1 the loop returns the $N$-cycle if and only if all critical values of $\prod_k(\lambda-\alpha_k)$ lie inside the circle $|c|$, i.e., the output answers a question about the location of the roots of a polynomial. Since loops compose, a sequence of loops around different branch points evaluates a product in $S_N$, which is non-abelian already for $N=3$, and one ring per cycle realizes any $\sigma\in S_N$ (Supplementary Corollary~S1, Fig.~\ref{fig:mechanism}d). Multiplexing makes this evaluation cheap. On \texttt{ibm\_aachen} one run of two jobs and 32~s of quantum time measured the target, the controls and a step-size scan at once. The same data also revealed two faulty ancillas, which the calibration had not flagged.

Besides the permutation, the target trajectories on both processors give the braid word of the ideal loop. Unlike the permutation, the braid word distinguishes the braid from its mirror image (Supplementary Section~S13). The monodromy is also related to the point-gap topology of the ring. Over the 19 phases measured on Odra, $\det[M(\theta)-E]$, with $E$ a complex reference point, winds once about the centre of the target curve and once about the centre of each of the three control curves. The main difference between the two configurations stems from how the eigenvalues are connected, since in the target one curve connects all three eigenvalues, whereas in the control each eigenvalue winds on its own small curve. Thus, the monodromy refines the winding number~\cite{Okuma2020,ZhangYangFang2020}.

Our experiment does not give a computational advantage, since for the ring the function is computed classically by tracking $N$ roots of a polynomial, at a cost polynomial in $N$. The evaluation becomes hard to replace classically only when the generator itself is intractable. For interacting excitations we estimate that the classical evaluation of the full class takes more than a year of workstation time at 14 to 16 qubits. However, the damping that the cascade needs also suppresses the signal of $k$ excitations as $e^{-kgT}$, and thus an advantage would need gain that compensates this damping, or a fault-tolerant encoding (Supplementary Section~S12).

However, it should be stressed that the map is not a quantum gate, and that the class does not certify non-reciprocity as such, since reciprocal rings with complex couplings can also braid. The braid can be also used in sensing, where it shows which degeneracy structure the loop encloses but not where it lies. This is a precondition for EP-based protocols~\cite{Hodaei2017}, but it gives no gain in sensitivity~\cite{LauClerk2018}.

Our diagnosis can be applied to other experiments of this kind. On Odra the braid was lost when the circuit lasted longer than $T_2$ and when the pulse sequence changed with the loop parameter, since compilation errors then varied with the phase and correlated the target and the control. Thus, the circuit duration must be short against $T_2$, and the pulse sequence must be fixed along the loop. The step size, in turn, scales the signal at fixed cost, and it should be as long as the branch of the logarithm allows. Finally, our approach can be used on processors with mid-circuit reset, since reset-engineered dissipation supplies the one-way couplings of reservoir engineering~\cite{MetelmannClerk2015} without ferrite circulators or dedicated parametric circuits~\cite{Sliwa2015,Ranzani2015}.

\section*{Methods}

\noindent\textbf{Devices.}
\emph{Odra} is a five-qubit IQM Spark processor operated at Wroc\l aw University of Science and Technology. The star topology couples one central qubit to four others, and the native operations are phased-RX and CZ~\cite{Ronkko2024}. In our experiment the mid-circuit reset is implemented as a measurement followed by a conditional $\pi$ pulse~\cite{Riste2012}, since the control electronics support fast feedback conditioned on the readout~\cite{Ronkko2024}. For the noise-model prediction we used the calibration of 24 September 2026 with $T_1=16.3~\mu$s, $T_2^{\rm Ramsey}=4.4~\mu$s, CZ and readout fidelities of 99.12\% and 98\%, and durations of 1.572~$\mu$s, 60~ns and 20~ns for the reset, the CZ and a single-qubit gate. The data were taken on 29 September 2026, from 09:17 to 12:49, in three consecutive blocks (target $dt=0.5$, control $dt=0.5$, target $dt=0.15$). The seeded transpilation chose the layout (logical to physical) $[2,3,0,4,1]$. The calibration taken on the morning of the run (29 September 2026, 04:36 UTC, chip M202\_F0W1236\_A26\_H02) gives, over the five qubits, $T_1=10$--$20~\mu$s, $T_2^{\rm Ramsey}=3$--$6~\mu$s and $T_2^{\rm echo}=7$--$10~\mu$s, single-qubit and CZ fidelities of 99.85--99.92\% and 99.03--99.20\%, and readout fidelities of 97.0--98.8\%. \emph{ibm\_aachen} is a 156-qubit IBM Heron~r3 processor with heavy-hex coupling, accessed through the Qiskit Runtime service. Its calibration of 3 October 2026 gives, as medians over qubits, $T_1=218~\mu$s, $T_2=236~\mu$s, CZ and readout errors of $1.5\times10^{-3}$ and $5.9\times10^{-3}$, and durations of 2.2~$\mu$s for measure and reset and 68~ns for CZ.

\noindent\textbf{Circuit.} Each step of length $dt$ applies two operations to every ring bond $i\!\to\!j$. The first unitary operation is the coherent hop
\begin{equation}
U_{\rm hop}=\exp\Big(-\tfrac{1}{2}g\,dt\,\big[e^{-i\phi}\adag_j\hat a_i-\mathrm{h.c.}\big]\Big),
\end{equation}
and the second is a collision with an ancilla,
\begin{equation}
U_{\rm coll}=\exp\Big[-i\sqrt{dt}\,\big(L\sigma_{+}^{\rm anc}+L^{\dagger}\sigma_{-}^{\rm anc}\big)\Big],\qquad L=\sqrt{g}\,\big(\hat a_i+e^{i\phi}\hat a_j\big),
\end{equation}
after which the ancilla is reset before its reuse. The feedback bond carries $\phi=-(\theta+\pi)$ and the cascade bonds $\phi=\pi$.

These gates give equation~(\ref{eq:Mring}). For a single bond and the one-excitation subspace, the hop and the collision each contribute half of the drift element $M_{ji}=-g\,e^{-i\phi}$, which carries amplitude from mode $i$ to mode $j$. Note that their contributions to the reverse element $M_{ij}$ have opposite signs and cancel, which makes the bond one-way. Moreover, the collision damps both modes and adds $-g/2$ to $M_{ii}$ and $M_{jj}$. For $g=\varepsilon$ on the cascade bonds and $g=|c|$ on the feedback bond the off-diagonal elements reproduce equation~(\ref{eq:Mring}) with $c=|c|e^{i\theta}$. The diagonal then collects the damping, $-\varepsilon$ for $\hat a_1$ and $-(\varepsilon+|c|)/2$ for $\hat a_0$ and $\hat a_2$, so it is uniform for $|c|=\varepsilon$. The same elements are obtained numerically from the gates of the circuit at small $dt$, with differences below $4\times10^{-4}$.

In our experiment each circuit uses five qubits, three ring qubits (logical qubits 0--2) and two ancillas (logical qubits 3 and 4). The first two collisions use fresh ancillas, and the third reuses the first after one reset. \emph{Collision check:} before every run the product Givens$(i,j)$, partial exchange$(i,\mathrm{anc})$, Givens$(i,j)^\dagger$ is compared with the generic collision unitary in the one-excitation subspace, with a tolerance of $10^{-9}$ (observed $8\times10^{-16}$). \emph{Control:} the detunings $(-2,0,+2)\,\varepsilon$ are added as virtual $z$ rotations. \emph{Compilation:} each setting was transpiled once (Qiskit 2.1.2, optimization level 3, fixed seed; the run checkpoints also record iqm-client 34.0.4 for the runs of 8 November) with a symbolic angle, and this angle was bound to each phase only afterwards. The checkpoint confirms that the sequence of non-$z$ operations is the same for all phases, i.e., the pulse sequence does not change along the loop.

\noindent\textbf{Reconstruction and tracking.}
\emph{Reconstruction:} for the state prepared on ring qubit $k$ and readout qubit $i$, $A_{ik}=\langle\sigma_x^{(i)}\rangle+i\langle\sigma_y^{(i)}\rangle$ from the shots in which every other ring qubit and the ancillas read $\lvert0\rangle$, without renormalization, so that $A$ keeps the damping of the signal, and $M=dt^{-1}\log A$. \emph{Phases:} $\theta_n=2\pi n/19$, $n=0,\dots,18$. \emph{Tracking:} labels at $\theta_0$ by increasing imaginary part, then linear sum assignment between the eigenvalues of $M(\theta_n)$ and $M(\theta_{n+1})$ with the smallest sum of distances $|\lambda-\lambda'|$, and the last phase matched back to the first, since the circuits at $\theta=2\pi$ and $\theta=0$ are identical. The labels found there give the permutation, and its cycle type is the class. \emph{Orientation:} the cycle type does not distinguish $(1\,2\,0)$ from $(2\,0\,1)$, so we repeated the bootstrap of the Odra data at $dt=0.5$ with 2000 resamples and recorded the exact permutation. The target gave $(1\,2\,0)$ in all 2000 resamples and the control the identity in all 2000. \emph{Phase grid:} every second or every third phase gives the same class. \emph{Bootstrap:} multinomial resampling of the counts of every setting and phase with the observed shot number, with reconstruction and tracking repeated for each resample. Frequencies in the text are fractions of resamples that return a given class, and error bands in the figures are the 16th and 84th percentiles of the resampled trajectories after matching their labels to the point estimate at the first phase. \emph{Shuffled-phase null:} each resample also permutes the order of the phases at random before tracking. For the ideal ring this null gives the three-cycle in 65\% and the identity in 35\% of resamples. After removing the mode frequency shifts estimated from the control of the same run, the target data of 29 September and of 8 November both give the three-cycle in 66\% of shuffled resamples (a post hoc check, not used for any reported number). \emph{Uniform shift and amplitude scale:} the shift is $\mathrm{tr}\,M/3$, and $s$ is the least-squares factor between the measured $A$ and the ideal $e^{M_{\rm ideal}dt}$, averaged over phases. The factor of a single mode is the least-squares factor of one row of $A$ over all phases, and eigenvalue displacements are distances between optimally matched eigenvalues of the measured and ideal traceless generators (\texttt{compute\_error\_structure.py}).

\noindent\textbf{Noise-model predictions.} \emph{Odra:} We have simulated with the noise model and the calibration above the circuits compiled for a generic five-qubit star (30 CZ, depth 95, against 32 CZ and depth 72 of the device compilation). The simulation assumes equal $T_1$/$T_2$ on all qubits, no crosstalk or leakage and relaxation along the ALAP schedule, with 19 phases $\times$ $3\times10^4$ shots and 500 resamples. \emph{Aachen:} We have simulated the density matrix of the actual compiled circuits on each of the 14 copies with per-qubit $T_1$, $T_2$, gate and readout errors of the calibration of 3 October 2026, sampled at 300 shots, ten simulated experiments per configuration.

\noindent
\textbf{Multiplexing on \texttt{ibm\_aachen}.} We found that the compiled circuit fits on a connected six-qubit subgraph of the coupling map with 31 CZ, and we selected 14 disjoint subgraphs greedily by readout error, CZ error and $T_2$ (excluding couplers with an error above 2\%), with no coupler between two copies. Each copy was transpiled on its own subgraph (Qiskit 2.4.1, submitted with qiskit-ibm-runtime 0.46.1, in all runs on \texttt{ibm\_aachen}), and the 14 sub-circuits were composed in one 156-qubit circuit that has one classical register per copy and one symbolic angle per copy. In every phase all angles took the same value. We assigned the configurations in a fixed priority order: target $dt=0.5$ $\times3$, control $dt=0.5$ $\times8$, target $dt=0.15$ $\times2$ and target $dt=0.3$ $\times1$. We submitted the 18 settings $\times$ 19 phases as two jobs, each consisting of nine parameterized circuits with 300 shots. After the first job we compared, as a safety check, the post-selection acceptance of every copy with the simulation. Job identifiers are given in the deposited data. Dynamical decoupling and twirling were off, and the measured quantum time was 32~s.

\noindent\textbf{Repeat without the faulty patches (run 2).}
We reconstructed the seeded compilation of the two faulty copies after run 1 and found that the second ancilla sat on physical qubits 41 and 127 (for the first copy in 15 of the 18 settings, with the compilation reproduced in Qiskit 2.4.1). For the repeat we excluded all qubits of both copies and selected the remaining disjoint six-qubit patches as above (13 were found). We used 2 target copies, 10 control copies and one target copy at $dt=0.15$ with 180 shots per setting and copy, since the quantum time left, 26~s, allowed no more. The two jobs had the same safety check and took 22~s of quantum time. The threshold for the pooled control stayed at 0.95 (3000 resamples). Dynamical decoupling was off in both runs.

\noindent\textbf{Sensitivity analyses.}
For run 1 we chose the fault criterion (marginal probability of the second ancilla reading $1$ above 0.5, averaged over four settings and four phases) after looking at the data. We report the analysis without the faulty copies next to the analysis of all copies, and in run 2 we applied the same criterion. Bootstrap frequencies near a threshold depend on the number of resamples, and for the control we use 3000.

\noindent\textbf{Dynamical decoupling on Odra.}
The server inserts DD pulses into the idle windows of the pulse schedule (\texttt{iqm-client}, \texttt{DDMode.ENABLED}, standard strategy of 8-, 4- and 2-pulse sequences chosen by window length). Thus, the circuits and the pulse skeleton are those of the run of 29 September. For each configuration there are 19 phases $\times$ 18 settings $\times$ $1.5\times10^4$ shots per arm, with the arms in alternation. For the prediction we use the noise model above, with XX echoes in every idle window that fits them (about 26 pulses per circuit) and $T_2^{\rm echo}=\rho\,T_2^{\rm Ramsey}$ during protected idling. As a result, the prediction depends on the assumed $\rho$. The run took place on 8 November 2026 from 10:15 to 12:38 on the physical qubits of 29 September (layout $[2,3,0,4,1]$). The calibration of that morning gives $T_2^{\rm Ramsey}=2.5$, 4.5 and 7.1~$\mu$s and $T_2^{\rm echo}=6.8$, 8.0 and 11.2~$\mu$s on the ring qubits QB3, QB4 and QB1. After the run we computed, for a matrix element $f(\theta)$ of the measured one-step map, the weight of its first Fourier component $|f_1|^2/\sum_{n=-2}^{2}|f_n|^2$, with $f_n=\frac{1}{19}\sum_m f(\theta_m)e^{-in\theta_m}$.

\noindent\textbf{Use of AI tools.}
We used the AI assistant Claude Code (Anthropic; model Claude Opus~5.5, identifier claude-opus-5-5, in the final stage; model versions of earlier stages were not recorded) to write and run the code for the compilation of the circuits, the noise-model predictions, the multiplexing on ibm\_aachen, the bootstrap analysis and the figures, to check the numbers and the bibliography against the raw counts, the code and the sources, and to draft and revise the text. We directed this work, checked the results by an independent reanalysis of the raw counts and by manual consistency checks, and take full responsibility for the article.

{\sloppy\noindent\textbf{Code availability.}
The compilation, simulation, multiplexing and analysis code (\texttt{run\_spark\_v5.py}, \texttt{run\_spark\_v6.py}, \texttt{run\_spark\_v7.py}, \texttt{aachen\_mux.py}, \texttt{aachen\_run.py}, \texttt{compute\_results.py} and the figure scripts) is in the same repository, \url{https://github.com/barkol/odra-three-cycle}. In order to make the analysis reproducible, every bootstrap block draws from its own random stream, seeded by a fixed seed and the block name, and the linear algebra runs on one thread. In this way the analysis reproduces all reported frequencies exactly. The Monte Carlo error of a bootstrap frequency is about 0.004 with 3000 resamples and 0.01 with 500.\par}

\section*{Data availability}

Raw measurement counts of all runs (Odra 24 and 29 September and 8 November 2026, and the $ZZ$ and reset test of 7 December 2026; Aachen 3 October 2026, job identifiers db0n4994b8bs73aae8f0, db0n4gta9i7c7398qrp0 (3 October) and db0no97ic60s738mf2gg, db0nof14b8bs73aaeqc0 (4 October); Aachen 7 December 2026, dcbbakg7mhsc7393m760, dcbbar07mhsc7393m7d0), the calibration snapshot and the processed results behind all figures are in the public repository \url{https://github.com/barkol/odra-three-cycle} (folder \texttt{code/run\_artifacts}).

\section*{Acknowledgements}

K.B.\ and A.M.\ acknowledge support by the EuroHPC JU under Horizon Europe Grant No.\ 101194322 (QEC4QEA), which is co-funded by the Polish National Centre for Research and Development (NCBiR) under Decision No.\ DWM/EuroHPC/2023/429/2025. We acknowledge the use of IBM Quantum services. The views expressed are those of the authors and do not reflect the official policy or position of IBM or the IBM Quantum team.

\section*{Author contributions}

K.B.\ conceived the digital-dissipative realization, developed the theory, wrote the compilation and analysis code, planned and ran the Aachen experiment and drafted the manuscript with the AI assistance stated in Methods. A.M.\ contributed to the scientific discussion of the monodromy and of the content of the manuscript. A.G., K.\'S.\ and J.R.\ prepared and performed the experiments on Odra, processed and analysed the experimental data, and reviewed the manuscript. A.G.\ provided access to Odra through his research team. All authors discussed the results and commented on the manuscript.

\section*{Additional information}

\noindent\textbf{Competing interests.} The authors declare no competing interests.
\end{document}


\title{Supplementary Information: Braiding eigenvalues around a third-order exceptional point on superconducting quantum computers} \author{Karol Bartkiewicz} \email{karol.bartkiewicz@amu.edu.pl} \affiliation{Institute of Spintronics and Quantum Information, Faculty of Physics and Astronomy, Adam Mickiewicz University, 61-614 Pozna\'n, Poland} \author{Adam Miranowicz} \affiliation{Institute of Spintronics and Quantum Information, Faculty of Physics and Astronomy, Adam Mickiewicz University, 61-614 Pozna\'n, Poland} \author{Andrzej Gnatowski} \affiliation{Department of Control and Quantum Computing, Wroc\l aw University of Science and Technology, Wroc\l aw, Poland} \author{Krzysztof \'Swi\k{e}cicki} \affiliation{Department of Computer Engineering, Wroc\l aw University of Science and Technology, Wroc\l aw, Poland} \author{Jaros\l aw Rudy} \affiliation{Department of Control and Quantum Computing, Wroc\l aw University of Science and Technology, Wroc\l aw, Poland}  \begin{abstract} This Supplementary Information contains the formal statements and proofs underlying the theory of the main text (Theorem~S1, Corollary~S1, Lemma~S1 and Propositions~S1 and S2), together with the numerical procedures and parameters used. Equations, figures and other items numbered with the prefix S refer to this document; all other numbers refer to the main text. \end{abstract} \maketitle \textbf{Theorem S1 (feedback-activated $N$-cycle).}\ (i)~In the case without feedback ($c = 0$), the eigenvalues are $\alpha_1, \ldots, \alpha_N$, analytic in $\bm\alpha$, and the monodromy is trivial. (ii)~For $\bm\alpha = \bm 0$ and $c = 0$, the matrix is the single Jordan block $J_N$, which is an EP$_N$. (iii)~For $c \neq 0$, the discriminant of the characteristic polynomial $\chi(\lambda)$ of equation~(\ref{smeq:chi}) has an $A_{N-1}$ singularity at the EP$_N$. At $\bm\alpha = \bm 0$ the constant term is $-c$. (iv)~At $\bm\alpha=\bm 0$ a loop that winds the feedback phase once, $c=|c|e^{i\theta}$, realizes the $N$-cycle, which is the Coxeter element of $A_{N-1}$. For $\bm\alpha\neq\bm 0$, the $N$-cycle is implemented by the same loop if and only if all critical values of $\prod_k(\lambda-\alpha_k)$ lie inside $|c|$ (Lemma~S1).

\section{Discriminant, winding number and the two contours}

\label{sm:discr}
\begin{figure*}[t]
\centering
\includegraphics[width=\linewidth]{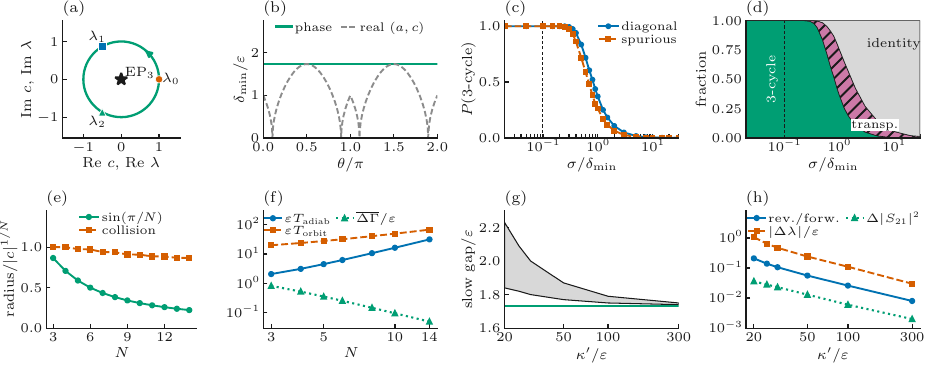}
\caption{Undetuned ring. (a)~At $|c|=\varepsilon$ the link $c$ traces a circle around the EP$_3$ at $c=0$, and the roots $\lambda_k$ rotate rigidly along the same circle by $2\pi/N$ per orbit. (b)~$\delta_{\min}$ on the phase loop and on the real-$(a,c)$ loop, whose gap collapses at $2(N{-}1)$ EP$_2$ crossings. (c)~Probability of the 3-cycle against the disorder $\sigma$, $20\,000$ draws per point, dashed line at $0.1\,\delta_{\min}$. (d)~Under diagonal disorder the 3-cycle gives way to a transposition (hatched) and then to the identity. (e)~Sufficient radius of equation~\eqref{smeq:radius} and nearest collision. (f)~Times at the fixed error $P=2.44\times10^{-3}$ of equation~\eqref{smeq:Poff}, $|c|=\varepsilon$, and the orbit mean of equation~\eqref{smeq:DeltaGamma}. (g,h)~Full model against the drift matrix at $N=3$, $\Gamma=1.4\,\varepsilon$: range of the slow gap along the orbit (green: effective value), reverse-to-forward ratio at a slow eigenvalue, largest eigenvalue displacement and r.m.s.\ difference of $|S_{21}|^2$ relative to its peak.}
\label{smfig:ochrona}
\end{figure*}

The eigenvalues of the ring, equation~(1) of the main text, are the roots of 
\begin{equation}
\begin{aligned}\chi(\lambda) ={}& \lambda^N + p_{N-2}(\bm\alpha)\lambda^{N-2} + \cdots + p_1(\bm\alpha)\lambda\\ &+ (-1)^N\prod_k\alpha_k - c .\end{aligned}
\label{smeq:chi}
\end{equation}
 The constant term follows by expanding $\chi(0)=\det(-M)$ along the first column, as the cofactor of the entry $-c$ is lower-triangular with unit diagonal. The triangular structure at $c=0$ yields parts (i) and (ii) of Theorem~S1. Where the discriminant $\Delta$ vanishes, two eigenvalues coalesce, and for a closed contour $\gamma$ we define $W=(2\pi)^{-1}\oint_\gamma d\arg\Delta$. We have $\Delta\propto c^{N-1}$ on the phase loop at $\bm\alpha=0$, so $W=N-1$ holds and the gap stays constant. The discriminant is real for real $(\bm\alpha,c)$, so the loop passes through $\Delta=0$ instead of encircling it, $W$ is not defined and the tracked permutation depends on the regularization (figure~\ref{smfig:ochrona}(a,b)).

\section{The $N$-cycle for arbitrary $N$}

\label{sm:proof}
\textbf{Roots.}
At $\bm\alpha=\bm0$ equation~\eqref{smeq:chi} reduces to $\chi=\lambda^N-c$, and 
\begin{equation}
\lambda_k = c^{1/N}\,\omega^k , \qquad \omega = e^{2\pi i/N}.
\label{smeq:roots}
\end{equation}
 The phase $2\pi/N$ is picked up by each root on $c=re^{i\theta}$, so $\lambda_k(2\pi)=\lambda_{k+1\bmod N}(0)$, and the roots form a rigidly rotating $N$-gon with $\delta_{\min}=2r^{1/N}\sin(\pi/N)$. The universal unfolding of the $A_{N-1}$ singularity~\cite{Arnold1970,AGV1988,Brieskorn1970} is given by the polynomial, and the loop maps to the Coxeter element~\cite{Arnold1970,Brieskorn1970,Coxeter1951}. On general loops the invariant $W$ fixes the parity and, on a simple closed curve, the number of cycles (\SMs{11}).

\textbf{Radius.} The branches are analytic off $\Delta=0$~\cite{Kato1966}, and the monodromy is invariant under deformations that stay in that set. We write
\begin{equation}
M=M_{\rm ring}(\bm0,c)+\delta M,\qquad D=\mathrm{diag}(1,\nu,\ldots,\nu^{N-1}),
\end{equation}
with $\nu=|c|^{1/N}$. Then
\begin{equation}
D^{-1}M_{\rm ring}(\bm0,c)D=\nu U
\end{equation}
with $U$ unitary, and by the Bauer--Fike theorem~\cite{BauerFike1960} every eigenvalue of $M$ lies within $\|D^{-1}\delta MD\|_2$ of a vertex of the $N$-gon. If this is below $\delta_{\min}/2$ the discs are disjoint, each holds one eigenvalue along $M_{\rm ring}+s\,\delta M$, and the loop realizes the $N$-cycle. For detuning and loss errors $\delta M$ commutes with $D$, and
\begin{equation}
\max_k |\alpha_k| < |c|^{1/N}\sin(\pi/N) = \delta_{\min}/2 .
\label{smeq:radius}
\end{equation}
At $|c|$ equal to the cascade coupling, $D$ is the identity and the bound holds for any $\|\delta M\|_2<\delta_{\min}/2$. The exact region for detunings is $\max_i|v_i|<|c|$ (\SMs{11}).

\textbf{Proposition S1 (position of a single back-coupling).}\
Move the single back-coupling of the ring matrix of the main text from the corner to an arbitrary position $(i,j)$ with $i>j$, so that it closes only the sub-chain of modes $j,\ldots,i$, of length $L = i-j+1$. Then every loop in the parameters $(\bm\alpha, b)$ that avoids the discriminant fixes the $N-L$ eigenvalues of the modes outside the sub-chain. A full $N$-cycle therefore requires $(i,j) = (N,1)$.

\noindent\textit{Proof of Proposition~S1.}\ In the ordering $\{1,\ldots,j-1\}$, $\{j,\ldots,i\}$, $\{i+1,\ldots,N\}$ the drift matrix is block upper-triangular and $\chi=\prod_{k<j}(\lambda-\alpha_k)\,\chi_L\prod_{k>i}(\lambda-\alpha_k)$. The $\alpha_k$ are single-valued, and along a loop that avoids the discriminant no root can pass from one factor to another. \qed

The corner requirement does not extend to several back-couplings. At $\bm\alpha=(1,0,-1)$ the entries $b_1$ at $(2,1)$ and $b_2$ at $(3,2)$ with $b_1+b_2=-1$, $b_2-b_1=e^{i\theta}$ give $\chi=\lambda^3+e^{i\theta}$.

\section{Analytic $A_{N-1}$ cusp for $N = 3$ and $N = 4$}

\label{sm:cusp}
For $N=3$ and $\bm\alpha=(a,0,-a)$ we have $\chi=\lambda^3-a^2\lambda-c$ and $D=4a^6-27c^2$. On $(a,c)=r(\cos\varphi,\sin\varphi)$ it changes sign exactly $2(N-1)=4$ times at every radius. The tracked permutation depends on the regularization: the identity for the constant offset $c=r\sin\varphi\pm i\eta$, and the 3-cycle for $c=r\sin\varphi-i\eta\cos\varphi$, where two EP$_2$ pairs share a branch~\cite{Demange2012}. For $N=4$ and $\bm\alpha=(a,b,0,-a-b)$ the discriminant at $b=0$ is $-16c(a^4+4c)^2$, with two sign changes only. At $b=3/10$ the real roots of a degree-twenty polynomial in $\tan(\varphi/2)$ give six crossings at $r\in\{0.5,1,2,5\}$. The count depends on the offset, as at $b=3$ it takes the values $2$, $4$, $6$ and $8$ for $r$ between $0.1$ and $100$.

\section{Numerical verification for $N = 3$ to $14$}

\label{sm:numerics}
The $N$-cycle for $N=3,\ldots,14$ is confirmed by tracking at $\bm\alpha=\bm0$. Figure~\ref{smfig:ochrona}(e) shows a comparison of equation~\eqref{smeq:radius} with the nearest collision, which was found from $300$ random starts by constrained minimization. It is an upper bound on the true radius. The monodromy at each collision is the $N$-cycle at $0.98$ of that radius and is not at $1.02$ of it.

\section{Adiabatic time scales}

\label{sm:adiab}
For adiabatic following to occur, $T\gg T_{\rm adiab}=2\pi|c|/\delta_{\min}^2$ is needed, i.e., $2\pi/3\approx2.1\,\varepsilon^{-1}$ at $N=3$, $|c|=\varepsilon$. For a constant-speed sweep started on the dominant branch, first-order perturbation theory gives the population off the target branch as 
\begin{equation}
P\simeq\Bigl(\frac{2\pi|c|}{NT_{\rm orbit}}\Bigr)^{2}\sum_{m=1}^{N-1}\bigl[2|c|^{1/N}\sin(\pi m/N)\bigr]^{-4}.
\label{smeq:Poff}
\end{equation}
 The ratio of the result of direct integration to this expression at $N=3$ is $1.13$ at $T_{\rm orbit}=20/\varepsilon$ ($P=2.8\times10^{-3}$) and $1.008$ at $320/\varepsilon$, and at $160/\varepsilon$ it is $1.012$, $1.009$, $1.008$ and $1.006$ for $N=4,5,6,8$. For $N=2$, where the exact solution is known~\cite{Berry2011}, it is $1.19$ and $1.010$. The orbit time at fixed error, which grows roughly as $N$ ($200$\,ns at $N=3$, $681$\,ns at $N=14$ for $\varepsilon=10^8$\,s$^{-1}$), is given in Fig.~\ref{smfig:ochrona}(f). Static spectra do not incur this error, which concerns the trackability of peaks during a sweep.

\section{Sensitivity and robustness}

\label{sm:robust}
A uniform trace shift leaves every eigenvalue difference invariant, and thus the tolerance~\eqref{smeq:radius} applies to the traceless part of an error. In figure~\ref{smfig:ochrona}(c,d) the disorder at $N=3$, $|c|=\varepsilon$ has standard deviation $\sigma$ in four classes: real diagonal, complex diagonal, real spurious couplings on three empty positions, and complex perturbations of all entries. There is no failure at $\sigma=0.1\,\delta_{\min}$ in $208\,000$ draws of each class ($95\%$ upper limit $1.8\times10^{-5}$). For $0.2\,\delta_{\min}$ the numbers of failures are $1$, $0$, $83$ and $2847$, and for $0.3\,\delta_{\min}$ they are $1498$, $91$, $5973$ and $51\,442$.

For independent rings at $\bm\alpha_i=\bm0$, $|c_i|=\varepsilon$ with residual coupling $G$, the smallest distance between the spectra of different blocks along the loop is denoted as $d$. Since the direct sum is normal at every $\theta$, the Bauer--Fike argument gives preservation of the permutation if
\begin{equation}
\|G\|_2<\min(d,\delta_{\min})/2.
\end{equation}
The condition is sharp, as
\begin{equation}
G=t\,[(\lambda_i-\lambda_j)/2]\,(|v_i\rangle\langle v_j|-|v_j\rangle\langle v_i|)
\end{equation}
at the closest pair forms an EP$_2$ at $t=1$, and the type is intact at $t=0.999$ and has changed at $t=1.001$. Rings of different length that have equal $|c|$ and mean frequency meet once per orbit, so they have to be detuned.

\section{Open-system description}

\label{sm:open}
This section and Section~\ref{sm:fit} concern an analog realization of the ring with continuous reservoirs and transmission readout, which is not used in the experiments of the main text. We give them as a proposal.
For mode $k$ driving mode $j$ with phase $\phi_{jk}$, the link is described by 
\begin{equation}
\begin{aligned}H_{j\leftarrow k} &= \frac{i\varepsilon_{jk}}{2}\bigl(e^{i\phi_{jk}}\hat a_j^\dagger \hat a_k - {\rm h.c.}\bigr),\\
L_{j\leftarrow k} &= \sqrt{\varepsilon_{jk}}\,(\hat a_j - e^{i\phi_{jk}}\hat a_k),\end{aligned}
\label{smeq:cascade}
\end{equation}
 with one loss channel for each mode. The master equation reproduces the drift matrix in the first moments,
\begin{equation}
\frac{d\langle\hat a_k\rangle}{dt}=\sum_jM_{kj}\langle\hat a_j\rangle.
\end{equation}
Each link loads its two modes with $\varepsilon_{jk}/2$. A ring with $\sum_k\alpha_k=0$ would need net gain and is unstable, so we use the all-passive ring with $\Gamma\geq\varepsilon$. A uniform $\Gamma$ only shifts the eigenvalues. Equalizing loss channels restore it if $|c|\neq\varepsilon$.

\textbf{Reservoir mode.}
In the three-tone realization~\cite{MetelmannClerk2015,Ranzani2015} the jump operator comes from a mode $\hat r$ of linewidth $\kappa'$ with
\begin{equation}
\begin{aligned}
H_{\rm res}&=J'\hat r^\dagger(\hat a_j-e^{i\phi_{\rm res}}\hat a_k)+{\rm h.c.},\\
L&=\sqrt{\kappa'}\hat r,\qquad J'=\sqrt{\varepsilon\kappa'}/2.
\end{aligned}
\end{equation}
If $\hat r$ at frequency $\lambda$ is eliminated, one obtains
\begin{equation}
\begin{aligned}
M_{jk}&=\frac{\varepsilon}{2}e^{i\phi}(1+g),\qquad M_{kj}=\frac{\varepsilon}{2}e^{-i\phi}(g-1),\\
M_{jj}&=M_{kk}=-\frac{\varepsilon}{2}g,
\end{aligned}
\end{equation}
with $g=(1+2\lambda/\kappa')^{-1}$. The two paths cancel the reverse amplitude if their phase difference is $\pi/2$. For a lock error $d$ between the coherent and the $(k,r)$ tone, the reverse amplitude is $\tan(d/2)$ at $\kappa'\to\infty$, and the cycle does not change for an error of $0.3$~rad. A coherent tone alone cannot make a link directional. Rotating it alone gives the identity at $\kappa'=20$, $50$ and $100\,\varepsilon$.

A gauge transformation makes the uniform ring translation invariant for $\gamma_0=\Gamma-\varepsilon$, and for $q=(\theta+2\pi m)/N$ the $2N$ eigenvalues obey 
\begin{equation}
(\lambda+\gamma_0-i\varepsilon\sin q)(\lambda+\kappa'/2)+\varepsilon\kappa'\sin^2(q/2)=0 .
\label{smeq:bloch}
\end{equation}
 A slow and a fast root coincide only if $\sin q=0$, and $q=\pi$ gives $\kappa'_c=\varepsilon[2+(4+2\gamma_0/\varepsilon)^{1/2}]^2$, i.e., $16\,\varepsilon$ at $\gamma_0=0$ and $17.6\,\varepsilon$ at $\Gamma=1.4\,\varepsilon$. Above it the eigenvalues split into two $N$-cycles, and below it (down to at least $5\,\varepsilon$) they form one $2N$-cycle. We confirmed the switch at $0.98$ and $1.02$ of $\kappa'_c$ for $N=3,4,5$, $\gamma_0/\varepsilon=0,0.1,0.4,1$. The distance from the effective model is quantified in Figure~\ref{smfig:ochrona}(g,h). For $\kappa'/\varepsilon=20$, $25$, $30$ and $50$ the tolerated relative error of $J'$ is $7$, $21$, $33$ and $74\%$. A four-parameter fit of the effective model to the noiseless full spectrum returns the phase within $0.011$~rad at $\kappa'=20\,\varepsilon$, against a statistical error of $0.23$~rad at 20~dB.

\textbf{Noise and photon number.} The passive model obeys $M+M^\dagger\leq0$ at every $\theta$ and $\kappa'$, so it has no gain and no transient amplification, and a reservoir at occupation $n_r$ with cold other baths gives each slow mode $0.51$ to $0.62\,n_r$ at $\kappa'=20\,\varepsilon$. Assuming ports of $0.1\,\varepsilon$ on modes $1$ and $N$, a self-Kerr coefficient $K_{\rm s}/2\pi=100$\,kHz and a $3$\,K amplifier at $5$\,GHz ($12.5$ quanta), weak-probe linearity allows $28$ photons in the ring, a $20$\,dB point takes $490\,\mu$s and the $24$ spectra of the joint fit about $6$\,s ($23$\,s at $26$\,dB).

\textbf{Tones and devices.}
All tone frequencies are derived from reference frequencies $\bar\omega_k$, so the frequency sum around each link triangle vanishes and a mode at $\bar\omega_k+\delta_k$ enters as $\alpha_k=-i\delta_k$. Integrating the laboratory-frame equations with counter-rotating terms for $|\delta_k|\leq5\,\varepsilon$, with each tone on its own pair of modes and tone spacings of at least $40\,\varepsilon$, the Floquet exponents agree with the rotating frame within $0.08\,\varepsilon$. One coupler driven by all nine tones gives $0.6\,\varepsilon$. The links therefore need separate couplers. The labeled $N$-cycle at $\kappa'\geq20\,\varepsilon$ is unchanged by random detunings in $[-\varepsilon,\varepsilon]$ for $N=3,4$ ($60$ draws at each $\kappa'$). At $\kappa'=20\,\varepsilon$ the links require $\kappa'/2\pi\geq320$\,MHz and $J'/2\pi\approx36$\,MHz. This is beyond the device of Ref.~\cite{Sliwa2015}, with reservoir linewidth $50$\,MHz, for which the same design gives $\varepsilon\approx1.6\times10^{7}$\,s$^{-1}$ and $T_{\rm orbit}\approx1.3\,\mu$s. The field of the all-passive ring decays at the rate $\Gamma$ ($1/\Gamma\approx7$\,ns), so an orbit relabels the resonances and does not carry a stored state.

\section{The Stokes phenomenon and the state-transfer obstruction}

\label{sm:stokes}
Each WKB branch carries the factor $\exp[\int\mathrm{Re}\,\lambda_k\,dt]$, which means that the branch with the largest real part dominates, and a state found on a subdominant branch is recaptured across a Stokes line~\cite{Berry2011}. The accumulated asymmetry is 
\begin{equation}
\begin{aligned}\Delta\Gamma &= \oint_\gamma \bigl(\mathrm{Re}\,\lambda_{\rm dom} - \mathrm{Re}\,\lambda_{\rm sub}\bigr)\,dt = \overline{\Delta\Gamma}\,T_{\rm orbit},\\ \overline{\Delta\Gamma}&=\frac{2N}{\pi}\sin\frac{\pi}{N}\Bigl(1-\cos\frac{\pi}{N}\Bigr)|c|^{1/N},\end{aligned}
\label{smeq:DeltaGamma}
\end{equation}
 so that slowing the traversal strengthens dominance, and at $N=3$, $|c|=\varepsilon$ we obtain $\overline{\Delta\Gamma}=0.83\,\varepsilon$ and $\Delta\Gamma=16.5$ at $20/\varepsilon$. In it a uniform loss offset cancels, so the all-passive variant does not lift the obstruction.

\begin{figure*}[t]
\centering
\includegraphics[width=\linewidth]{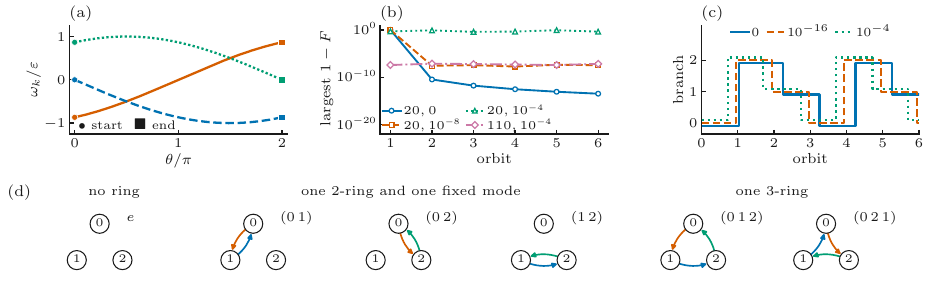}
\caption{Spectrum, state and group at $N=3$. (a)~Peak frequencies $\omega_k=-\mathrm{Im}\,\lambda_k$ over one orbit. (b)~Largest infidelity among three orthogonal input eigenmodes at the end of each orbit, from $\dot{\psi}=M(\theta(t))\,\psi$ at $\bm\alpha=0$ and constant speed in 80-digit arithmetic, with white noise of strength $\eta$ added to each normalized input; curves labeled by $\varepsilon T_{\rm orbit},\eta$. Without noise the inputs agree to $3\times10^{-11}$ after two orbits at $T_{\rm orbit}=20/\varepsilon$. (c)~Branch occupied by input 0 at $T_{\rm orbit}=110/\varepsilon$ for the noise strengths $\eta$ shown, curves offset vertically. (d)~The group $S_3$ with one ring per cycle: arrows show $i\to\sigma(i)$ on eigenvalue labels, and a label with no arrow is fixed.}
\label{smfig:stany}
\end{figure*}

\textbf{Exact statement at constant speed.}
The ring reads
\begin{equation}
iz\Omega\,\frac{dY}{dz}=(A+czE_{N1})Y,
\end{equation}
with $\theta=\Omega t$, $T=2\pi/\Omega$, $z=e^{i\Omega t}$, where $A$ is the constant bidiagonal part and $z=0$ is a regular singularity with exponents $\alpha_k/i\Omega$. One orbit thus has the multipliers $e^{\alpha_kT}$ for every $T$ and $|c|$. The orbit map $U$ at $\bm\alpha=0$ is conjugate to $\exp(TJ_N)$, which is a unipotent matrix with one Jordan block, so $U^N\neq\mathbb{1}$ for every $T$ and every input converges to its single eigenvector. We checked this in high-precision arithmetic: for $N=2$ to $6$ the matrix $(U-\mathbb{1})^N$ vanishes to working precision, while $(U-\mathbb{1})^{N-1}$ does not. The smallest fidelity with the target is
\begin{equation}
F_{\min}\simeq(2\pi|c|/NT)^2[2|c|^{1/N}\sin(\pi\lfloor N/2\rfloor/N)]^{-4},
\end{equation}
i.e., $(T_{\rm adiab}/3T)^2$ at $N=3$. At $T=20,80,320$ direct integration from $\theta_0=-\pi$ gives $1.28\times10^{-3}$, $7.7\times10^{-5}$ and $4.8\times10^{-6}$, against $1.22\times10^{-3}$, $7.6\times10^{-5}$ and $4.76\times10^{-6}$ from the formula, while $\exp(-\Delta\Gamma)$ is $7\times10^{-8}$ at $T=20$ and $10^{-115}$ at $T=320$. The obstruction is thus a power law (figure~\ref{smfig:stany}(a--c)).

\textbf{Other routes.}
Shortcuts tailored to the native controls~\cite{Chavva2026} and a diabolic point combined with an EP~\cite{Qu2026} compensate the differential. For the constant-speed loop, $\alpha_j=ij\dot\theta/N$ makes the eigenstates of the undetuned ring exact solutions, similarly to the transitionless driving of Ref.~\cite{Berry2011}, so $U^N\propto1$ at every $T_{\rm orbit}$. An error in these detunings is amplified: at $N=3$ a relative error of $10^{-2}$ gives a worst-input fidelity of $0.99$ at $T_{\rm orbit}=2.5/\varepsilon$ and $0.50$ at $5/\varepsilon$, and an error of $10^{-8}$ gives $2\times10^{-3}$ at $20/\varepsilon$. At a diabolic degeneracy, a unitary analogue exists through the Wilczek--Zee holonomy~\cite{WilczekZee1984}.

\section{Read-out by model fitting}

\label{sm:fit}
This section concerns the analog realization of Section~\ref{sm:open} (proposal, not used in the experiments).
Using the spectral decomposition of the drift matrix, we calculate the transmission, 
\begin{equation}
|S_{21}(\omega)|^2 = \Bigl|\sum_k \frac{(\bm w \cdot R_k)(L_k \cdot \bm w)}{-i\omega - \lambda_k}\Bigr|^2 ,
\label{smeq:S21}
\end{equation}
 with a uniform probe vector $\bm w$. At $\Gamma=1.4\,\varepsilon$, $|c|=\varepsilon$ the mean linewidth is $2.80\,\varepsilon$ and the narrowest peak varies between $0.80$ and $1.80\,\varepsilon$, so $\delta_{\min}/\gamma$ for it is $2.17$ at best, $1.51$ at its mean width and $0.96$ at the widest phase. We find at most two interior maxima on a grid of $420$ frequencies and $241$ phases. The data carry additive white Gaussian noise of standard deviation $10^{-\mathrm{SNR}/20}$ of the largest $|S_{21}|^2$ along the orbit, used as known in the $\chi^2$ test, and the scale follows from a linear equation.

\textbf{One spectrum.}
We fit $(\theta,\Gamma,|c|,\text{scale})$ using blind starts in $\Gamma\in[0.9,3]\,\varepsilon$, $|c|\in[0.3,2]\,\varepsilon$, $400$ trials per point. For 6~dB, 20~dB and 26~dB, the r.m.s.\ phase error is $0.77$~rad, $0.23$~rad and $0.12$~rad, respectively. The ring at $\bm\alpha=(1.5i,0,-1.5i)$, with identity monodromy, is fitted by this model with $\chi^2\approx1.01$ at 20~dB, so one spectrum says nothing about the monodromy.

\textbf{Joint fit.}
We fit $24$ spectra at relative settings $2\pi j/24$ with parameters $(\theta_0,\Gamma,|c|,\text{scale},\bm\alpha)$, sixteen blind starts and the same windows. The rule rejects if $\chi^2>1+3\sqrt{2/n}$ with $n$ data points, is undecided if a parameter sits on a window edge or if forcing the fit onto the discriminant raises $\chi^2$ by less than $9$, and otherwise certifies. Near-collision devices at $\pm2\%$ have certificates in about half of the trials at 40~dB and in at most $2\%$ at 30~dB and below, with no false certificate. In these simulations, the errors not in the model amount to $5\%$ for the cascade couplings and probe amplitudes, $0.1$~rad for probe phases, and $0.05$~rad and $2\%$ for the feedback pump per spectrum. Rejection means a mismatch above the noise and not a wrong type.

\begin{figure*}[t]
\centering
\includegraphics[width=\linewidth]{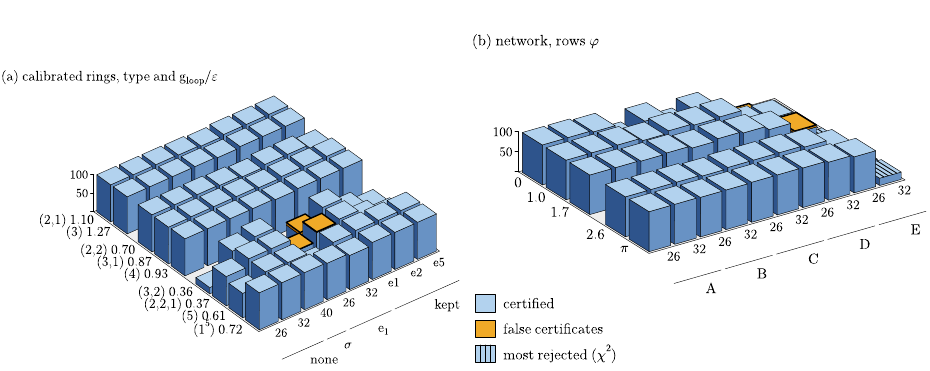}
\caption{Read-out in simulation, bar height in per cent against the SNR in dB, exact values in \texttt{tab\_readout\_si.csv}. (a)~Calibrated devices, link model at $\kappa'=20\varepsilon$, worst-gap $\sigma$ of each type, $100$ trials per cell. None: only the detuning calibration error. Columns none and $e_1$: certified with the true type, with false certificates as orange caps. Column $\sigma$: labeled $\sigma$ correct, no error, 40~dB. Device kept: draws in which the device itself keeps the type, $400$ draws. Gaps separate $N=3,4,5$. (b)~Four-mode network at $\kappa'=40\,\varepsilon$, phased probe, $w=0.5\,\varepsilon$, gap at the threshold. Errors not known to the fit: A none; B $1\%$ and $0.02$~rad on links, reservoirs and pump, per spectrum on the pump; C probe only, $1\%$ and $0.02$~rad; D B and C together; E as D with $2\%$, $0.04$~rad on links, reservoirs and pump and $0.05$~rad on the probe. Trials: $100$, in E $60$. Columns B, D and E use $\Gamma=1.6\,\varepsilon$, otherwise $\Gamma=1.5\,\varepsilon$.}
\label{smfig:readmaps}
\end{figure*}

\textbf{Programmed devices.}
For the calibrated devices of \SMs{11} we generate spectra from the $2N$-mode model at $\kappa'=20\varepsilon$, using uniform probes on the modes. The fit has known $\kappa'$ and parameters $(\theta_0,\gamma_0,|c|,\text{scale},\delta_1,\ldots,\delta_N)$, and the verdict is based on the slow-sector monodromy of the fitted device. In place of the discriminant test, we demand that at least $95\%$ of $24$ samples from the Gaussian approximation of the fit covariance give the same type. A blind fit with the ideal drift matrix gives the correct type $(3,2)$ in $0$ of $400$ trials. A blind link-model fit reaches the true cost in at least $85\%$ of the trials for seven types, but only in $57$ to $73\%$ for $(3,1)$ at $N=4$ and in about $20\%$ for the $N=5$ identity, and the fit leaves the mode assignment open, as a uniform probe does not fix it. We therefore use local detuning values $\delta_k+0.02\,\varepsilon\,\xi_k$ in figure~\ref{smfig:readmaps}(a), where $\xi_k$ is standard normal, the window is $\pm0.3\,\varepsilon$ and there are $8$ starts. For the devices with $N\le4$ at 26 and 32~dB, the labeled $\sigma$ at level $e_1$ is correct in all $100$ trials. It is correct in $64$ and $76\%$ for $(3,2)$, in $95$ and $97\%$ for $(2,2,1)$, and in $63$ and $67\%$ for the $5$-cycle, and in all trials for the $N=5$ identity. Level $e_1$ has $1\%$ on links, pump magnitude and probe amplitudes and $0.02$~rad on link and probe phases, $e_2$ has $2\%$, $1\%$ on the pump magnitude and $0.05$~rad, and $e_5$ has $5\%$, $2\%$ on the pump magnitude, $0.05$~rad on link phases, $0.1$~rad on probe phases and $0.05\,\varepsilon$ on the local detunings. We did not test a fit that includes these errors, a frequency offset of the reservoirs, or $N=6$.

\section{Worked example: $\sigma = (0\;1\;2)(3\;4)$ in $S_5$}

\label{sm:s5}
\textbf{Corollary S1 (arbitrary permutation).}\
For any $\sigma \in S_N$ with cycle decomposition $\sigma = C_1 \circ \cdots \circ C_m$ and $|C_i| = n_i$, the block-diagonal drift matrix
\begin{equation}
M_\sigma = \bigoplus_{i=1}^m M^{(n_i)}_{\rm ring}(\bm\alpha_i, c_i)
\end{equation}
together with a simultaneous loop around the singularities of all blocks realizes the cycle type of $\sigma$, and with distinct detunings and the labels of section~S11 it realizes $\sigma$ itself. The corresponding Hamiltonian is $\hat H_\sigma = \sum_i \hat H_{\rm ring}^{(i)}$, and a full return requires $\mathrm{lcm}(n_1, \ldots, n_m)$ orbits.

\emph{Proof of Corollary S1.}
The blocks do not mix, so the monodromy factorizes and each factor is an $n_i$-cycle of Theorem~S1. In order to fix $\sigma$, we name the eigenvalues of block $i$ at the base point in the order of $C_i$ or, for distinct detunings with all critical values of the block inside $|c_i|$, we assign the detunings so that the labels run in that order. \qed

For $\sigma=(0\,1\,2)(3\,4)$ we take a 3-ring and a 2-ring at $\bm\alpha_i=\bm0$, $|c_i|=\varepsilon$, with gaps $\sqrt3\,\varepsilon$ and $2\,\varepsilon$. Their spectra meet once per orbit at equal mean frequency, so we detune the 2-ring by $4\,\varepsilon$. Then $d=2.10\,\varepsilon$ and the threshold of \SMs{6} is $\|G\|_2<\sqrt3\,\varepsilon/2$. The permutation is implemented in one orbit and the labels return after $\mathrm{lcm}(3,2)=6$ orbits. In the same way, all seven cycle types of $S_5$ follow with at most two rings, and figure~\ref{smfig:stany}(d) shows $S_3$.

A ring on $n$ modes uses $n$ couplings, one of them the feedback link, so an arbitrary $\sigma\in S_N$ uses at most $N$ couplings, with equality when $\sigma$ has no fixed point, and at most $\lfloor N/2\rfloor$ swept phases. A single ring with static detunings uses $N$ couplings and one phase for every $\sigma$, at a smaller gap. To implement the $N$-cycle, a reciprocal chain tuned to an EP$_N$ uses $N-1$ couplers and one on-site parameter that must modulate gain or loss, and the gap of the chain varies along the loop.

\section{Proofs and data for programming by static detunings}

\label{sm:program}
Here $P(\lambda)=\prod_k(\lambda-\alpha_k)$, $\chi=P-c$, the critical points $x_i$ are repeated by multiplicity, $v_i=P(x_i)$, and modes are numbered from $0$.

\textbf{Lemma S1 (cycle type from critical values).}\
Let $\mathcal{C}$ be a simple closed curve in the $c$ plane that contains no critical value, and let $K$ be the number of indices $i$ with $v_i$ inside $\mathcal{C}$. The monodromy of $\mathcal{C}$ then has $m=N-K$ cycles, its cycle lengths are the degrees of $P_{\bm\alpha}$ on the components of the preimage of the interior of $\mathcal{C}$, and the discriminant winding is $W=K$. The phase loop $|c|=\mathrm{const}$ thus realizes the $N$-cycle if and only if $\max_i|v_i|<|c|$, and the identity if and only if $\min_i|v_i|>|c|$.

\textbf{Proof of Lemma S1.}
Take $D$ to be the interior of $\mathcal{C}$ and $U$ to be a component of $P^{-1}(D)$. If $\mathbb{C}\setminus U$ had a bounded component $B$, $P(B)=D$ and $B$ would lie in the preimage of $D$. This is a contradiction, so $U$ is simply connected. The restriction $P:U\to D$ is proper of some degree $d$, and Riemann--Hurwitz gives $1=d-r$ with $r$ critical points in $U$ (this is the count of Proposition~2.1 of Ref.~\cite{EKS2011}, written there for a circle). Lifting $\mathcal{C}$ moves the $d$ preimages of a base point cyclically, since $\partial U$ covers $\mathcal{C}$ with degree $d$. The discriminant of $P-c$ equals $\pm N^N\prod_i(c-v_i)$, which gives $W=K$. Then summing $d-1$ over the components gives $K=N-m$. In all of the $1241$ random cases with $N=2,\ldots,7$, the number of cycles was $N-K$. \qed

\textbf{Labels.} For distinct $\alpha_k$, $D=\{|c|<R\}$ and a base point $c_b$ on $\partial D$, the lifts of the ray from $0$ to $c_b$ start at the zeros of $P$ and are disjoint when the ray contains no critical value, so label $k$ lies on the boundary of the component that contains $\alpha_k$, and the cycles of $\sigma$ are the sets of labels in the components. On the same $1241$ cases this agrees with an independent criterion without tracking, in which each critical point with $|v_i|<R$ joins the two zeros reached by the Newton flow $\dot z=-P/P'$ from its descent directions.

\textbf{Purely detuned modes.} Let $\alpha_k=-i\delta_k$ with distinct real $\delta_k$ of ranks $r=0,\ldots,N-1$, $\mu=i\lambda$, $\tilde c=i^Nc$, $q(\mu)=\prod_k(\mu-\delta_k)$. One real critical point lies in each gap, with $v_r=q(x_r)$, $\mathrm{sign}\,v_r=(-1)^{N-1-r}$.

\emph{Proposition S2.} For $\mathrm{Im}\,\tilde c_b>0$ the labeled monodromy of the counterclockwise circle $|\tilde c|=R$ is $\sigma=t_+\circ t_-$, with $t_\pm$ the product of the swaps $(r\;\;r{+}1)$ over $r$ with $\pm v_r>0$, $|v_r|<R$, and $t_-$ acting first. For $\mathrm{Im}\,\tilde c_b<0$ it is $\sigma^{-1}$.

\emph{Proof.}
All critical values are real and nonzero, so we take $\tilde c_b=iR$. Along the segment from $iR$ to $-iR$ we split the circle, and the loop is the boundary of the left half-disc $D_-$ followed by the boundary of the right half-disc $D_+$. By the count of Lemma~S1, a component of $q^{-1}(D_-)$ that meets the real axis does so in an interval where $q<0$, with two zeros at its ends. The component has degree $2$ and swaps ranks $r$ and $r+1$ if its critical value satisfies $|v_r|<R$, and otherwise each zero lies on a component of degree $1$. The lifts of the segment carry the labels. This gives $t_-$ and then $t_+$, and the lower half-plane is obtained from complex conjugation. \qed

\begin{figure*}[t]
\centering
\includegraphics[width=\linewidth]{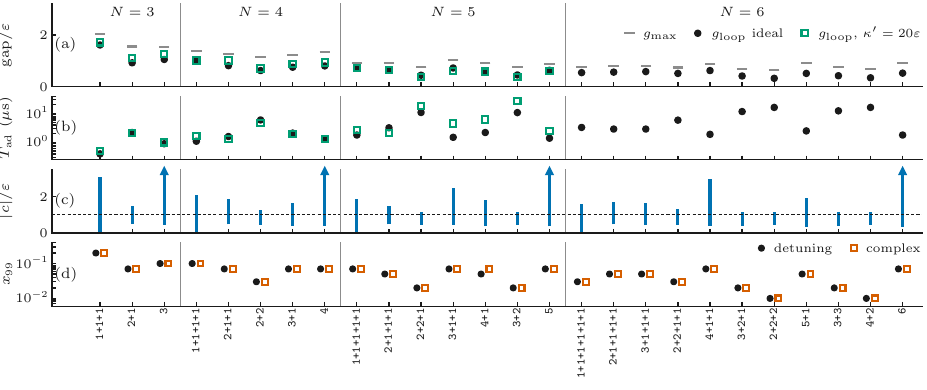}
\caption{Ladders per cycle type at $|c|=\varepsilon$, $|\delta_k|\le2\varepsilon$, $\varepsilon=10^8\,\mathrm{s}^{-1}$, in the ideal drift matrix and, for the worst-gap $\sigma$, in the full link model at $\kappa'=20\varepsilon$ with detunings calibrated per $\sigma$. (a)~Gaps. (b)~$T_{\rm ad}$ from equation~\eqref{smeq:Pgeneral}. (c)~Window of $|c|$ that keeps the type (arrows: unbounded), dashed line at the operating point. (d)~Error level $x_{99}$.}
\label{smfig:program}
\end{figure*}

\begin{figure*}[!htb]
\centering
\includegraphics[width=\linewidth]{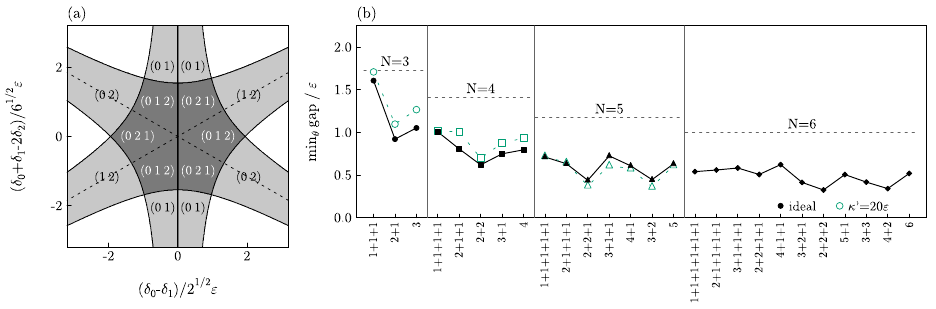}
\caption{Programming by static detunings at $|c|=\varepsilon$. (a)~Labeled permutation for $N=3$ on the zero-trace plane of detunings, base point $\mathrm{Im}\,\tilde c>0$. Gray level: identity (white), transposition (light), 3-cycle (dark). Solid lines: critical value on the loop, gap zero. Dashed lines: $\delta_i=\delta_j$, where two labels collide at $c=0$ and the name of the permutation can change. (b)~Best minimum gap per cycle type at $|\delta_k|\le2\varepsilon$, in the ideal drift matrix (filled) and in the full link model at $\kappa'=20\varepsilon$ with calibrated detunings, worst $\sigma$ of the type (open).}
\label{smfig:programming}
\end{figure*}

\textbf{Ladders.}
We maximized $\min(g_{\rm loop},g_{\rm ray})$ at $|c|=\varepsilon$, $|\delta_k|\le2\varepsilon$ for each composition of $N$ into clusters along the detuning axis, with the pattern of critical values imposed, using differential evolution and a simplex polish, so the optima are lower bounds. Here $g_{\rm loop}$ is the minimum gap on the circle, $g_{\rm ray}$ is that on the labeling ray $\tilde c=it|c|$, $0\le t\le1$, and $g_{\max}$ is the largest gap on the loop. The best layout per type is depicted in Fig.~\ref{smfig:program}, the labeled permutation for $N=3$ over the plane of detunings in Fig.~\ref{smfig:programming}(a), and the detunings of every labeled $\sigma$ for $N\le6$ are given in \texttt{sigma\_table.csv}. The window of $|c|$ is obtained exactly from the critical values, and the quantity $x_{99}$ is the largest tested error level ($0.0025$ to $0.3$) with probability at least $0.99$ of the same labeled $\sigma$. The errors $x\varepsilon$ act on each $\delta_k$ and $x$ on $|c|/\varepsilon$ in the detuning case ($20\,000$ draws per level, Proposition~S2). In the complex case they act on $\mathrm{Re}\,\alpha_k$, $\mathrm{Im}\,\alpha_k$ and $|c|$, with a random $\sigma$ of the type per draw ($1000$ draws, direct tracking).

\textbf{Sweep time.}
For a constant sweep the first-order share of branch $m\neq n$ at the end of the orbit, with unit-norm eigenvectors $\hat R$ and projectors $\Pi_m$, is 
\begin{equation}
P(T)=\Bigl(\frac{2\pi}{T}\Bigr)^2\sum_{m\neq n}\frac{\|\Pi_m\,\partial_\theta M\,\hat R_n\|^2}{|\lambda_m-\lambda_n|^4},
\label{smeq:Pgeneral}
\end{equation}
 and here $T_{\rm ad}$ is the $T$ at which its maximum over $\theta$ and $n$ equals $10^{-3}$. It differs from $2\pi|c|/\delta_{\min}^2$ of \SMs{5}, as at $N=3$ it is $31/\varepsilon$ against $2.1/\varepsilon$. On three ladders integration at $T=320$ gives ratios to equation~\eqref{smeq:Pgeneral} that lie within $1\%$ of unity. If two branches come close in accumulated gain, as at $T=160$ on one ladder (share $0.29$), the estimate fails, so $T_{\rm ad}$ is used here only as a limit on the sweep rate of the spectral flow.

\textbf{Link model.} Each link from $k$ to $j$ has a coherent tone $J=\varepsilon/2$ with phase $\phi$, a reservoir mode with loss $\kappa'$ and couplings $g=\sqrt{\varepsilon\kappa'}/2$ with phase difference $\phi+\pi/2$, and the corner link carries $\phi=\theta+\pi/2$. For $\kappa'\to\infty$ this gives $\varepsilon e^{i\theta}$ with local loss $\varepsilon/2$ per link end. Labels follow by reducing the corner amplitude to zero at fixed phase, with the local loss of modes $0$ and $N-1$ kept fixed. We calibrated the detunings for each $\sigma$ starting from the ideal ladder with the base phase free, and six permutations of types $(2,2,1)$ and $(3,2)$ needed random starts and one of type $(5)$ a redesign. All $152$ permutations with $N\le5$ are reached, and we verified each independently by carrying the labels from the ideal limit along $\kappa'$ on a fine grid. Detunings of a device stay at least $0.03\,\varepsilon$ apart. At $\kappa'=40\varepsilon$ the standard search also reaches all $152$, with gap at least $0.46\,\varepsilon$ and $T_{\rm ad}\le9\,\mu$s. We did not complete $N=6$ at $\kappa'=20\varepsilon$, and we have not modeled the pump bandwidth, phase noise or higher-order mixing.

\section{Many-body monodromy and computational advantage}

\label{sm:mb}
\textbf{Model.} In the main text we read out the coherence between the vacuum and the one-excitation sector, and the same readout works for $k$ excitations. For an initial state $\lvert\mathrm{vac}\rangle+\lvert\psi_k\rangle$, as prepared in the readout, the density matrix has no coherences between the sectors $k+m$ and $m\ge1$, and jumps, which lower the excitation number on both sides, do not create them. Therefore, the block $\lvert\psi_k\rangle\langle\mathrm{vac}\rvert$ evolves exactly with the no-jump generator (in the collision model, with the no-jump Kraus operator of each collision) without postselection, which is not the case for an initial state with such coherences, e.g.\ $\lvert+\rangle^{\otimes N}$. For qubits (hard-core bosons) on the ring with an interaction $U$ between neighbours, this generator is
\begin{equation}
G_k=\sum_{ij}M_{ij}\sigma_i^+\sigma_j^--iU\sum_jn_jn_{j+1}
\end{equation}
on the sector of dimension $D=\binom{N}{k}$, with the uniform damping removed. We add random detunings $\alpha_j=iwu_j$ ($u_j$ uniform in $[-1,1]$, $w=0.4$, fixed seed), which break the translation symmetry and the integrability of the uniform ring. We set $|c|=1$ and compute the cycle type of the monodromy of all $D$ eigenvalues. We refine the grid of phases until every tracking step is below 0.3 of the smallest gap. Since the compiled circuit of the main text is exact only in the one-excitation subspace, the $k$-excitation sector would need the generic collision gates.

\begin{figure*}[t]
\centering
\includegraphics[width=\linewidth]{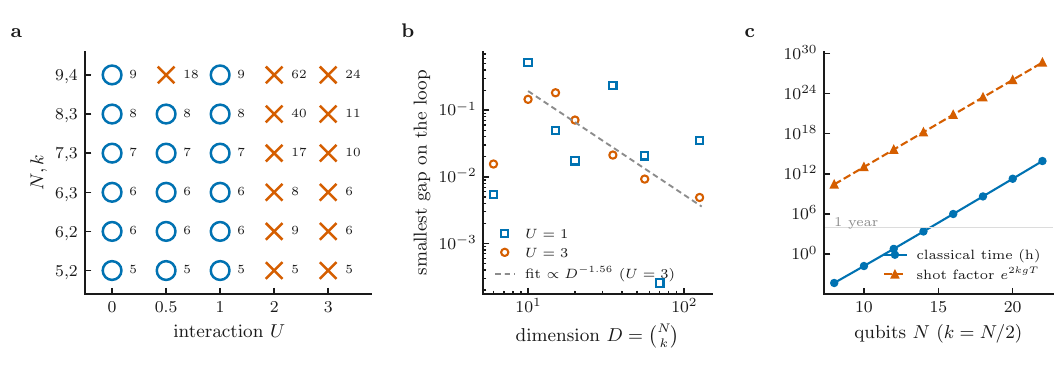}
\caption{Many-body monodromy. (a)~Class of the monodromy for $N$ qubits and $k$ excitations against the interaction $U$ (detunings $w=0.4$): circle, class of free fermions; cross, another class; number, longest cycle. (b)~Smallest gap on the loop against $D$, with a power-law fit at $U=3$. (c)~Classical cost of the full class, extrapolated from (b), and the factor $e^{2kgT}$ by which the damping of the cascade multiplies the number of shots ($gT=3$, $k=N/2$). Code: \texttt{code/advantage\_2026-11-07}.}
\label{smfig:mb}
\end{figure*}

\textbf{Classes.} At $U=0$ the qubits map by the Jordan--Wigner transformation onto free fermions with the boundary sign $(-1)^{k-1}$, and the class follows from the single-particle monodromy acting on $k$-subsets. The computed classes agree with this prediction in every non-degenerate case (figure~\ref{smfig:mb}(a)). With interaction the class leaves the free prediction, without a regular pattern and with cycles longer than $N$ (up to 62 at $N=9$, $k=4$, $U=2$). The class leaves the free prediction at $U=2$ and $3$ for every $D\ge10$ we computed, and at $D=126$ already at $U=0.5$. However, $U=1$ returns the free class at $D=70$ and $D=126$. This means that the dependence on $U$ is not monotonic and we see no threshold that decreases with $D$. Thus, the many-body monodromy is not fixed by single-particle data. The sector $N=8$, $k=4$ is not shown in figure~\ref{smfig:mb}(a), because its classes at $U=0$ and $3$ were not resolved on the finest grid.

\textbf{Cost.} The smallest gap on the loop decreases with $D$, approximately as $D^{-1.6}$ at $U=3$ for $10\le D\le126$ (figure~\ref{smfig:mb}(b)). The exponent is uncertain, since each $N$ has one realization of the detunings, and we obtain 0.86 with $D=6$ included, 1.69 for $D\ge15$ and 0.78 from the last two points. We estimate the cost of a classical evaluation of the full class as about $25D^3$ operations per phase times a number of phases proportional to the inverse gap. Extrapolated with $D^{-1.6}$ and a uniform grid of phases, which an adaptive grid would shorten, it exceeds a year on a workstation (330~GFLOP/s) between $N=14$ and $16$ for $k=N/2$ (figure~\ref{smfig:mb}(c)). However, this is not a quantum advantage, because the full class is an output of size $D$ and resolving eigenvalues at a gap $\Delta$ requires an evolution time $T\gtrsim1/\Delta$ also on the quantum device. As a result, the cost is exponential on both sides. A polynomial output, such as the end points after one loop of a few least-damped eigenvalues, can be computed classically by sparse Arnoldi iteration, by our estimate up to $D\sim10^8$ ($N\approx30$). Note that their cycles are not such an output, since at $U=3$ and $N=7$ to 9 even the least-damped eigenvalue is not returned to itself and its cycle runs through the bulk of the spectrum, where the gaps shrink. In one dimension tensor networks may reach further.

\textbf{Damping.} The decisive obstacle is the damping that the cascade needs, as a one-way coupling $g$ comes with a damping of the same order. As a result, the coherence of the $k$-excitation sector decays as $e^{-kgT}$, and the number of shots grows as $e^{2kgT}/\epsilon^2$, e.g., as $e^{90}$ at $k=15$ and $gT=3$. A window for an advantage opens only if this damping is compensated, by gain in the non-reciprocal links~\cite{Wanjura2020} or by a fault-tolerant block encoding, and only for a generator whose relevant spectral topology is beyond sparse and tensor-network methods. With the generic collision gates (20 CZ per three-qubit collision on all-to-all connectivity, 30 on a line, and 2 per hop) we estimate that at $N\approx35$ one step needs about $10^3$ CZ gates before the routing of the feedback link, and a circuit of 15 to 20 steps about $2\times10^4$, which calls for two-qubit errors of order $5\times10^{-5}$. BQP-complete topological functions, such as the additive approximation of the Jones polynomial~\cite{AJL2009}, rely instead on unitary representations of the braid group with a dense image.

\renewcommand{\thetable}{S\arabic{table}}
\section{Braid word and Jones polynomial of the measured braids}

\label{sm:jones}
The reconstructed spectra determine more than the permutation of the eigenvalues. To read out the braid word, between adjacent phases we interpolate the eigenvalues linearly and project them on a line, $\mathrm{Re}(e^{-i\phi}\lambda)$, of the complex plane. Whenever the strands at positions $p$ and $p+1$ exchange their order, we record the generator $\sigma_p^{\pm1}$, with the sign given by the perpendicular component, and the last step closes the loop with the recovered permutation. The word is fixed up to conjugation, and the link type of its closure is the same for six directions $\phi$ between 0.31 and 2.93 and for grids of every second and every third phase with all offsets. We compute the Jones polynomial $V(t)$ of the closure from the Kauffman bracket and check the code on the unknot, both trefoils and the three-component unlink.

The results are in Table~\ref{smtab:jones}. One loop of the target gives the word $\sigma_1^{-1}\sigma_2^{-1}$ on both processors, as the ideal loop does, and its closure is the unknot. Two loops, which repeat the data because $M(\theta+2\pi)=M(\theta)$, give a left-handed trefoil for our orientation of $\theta$ and our sign of crossings, the same for data and ideal. Therefore, the data distinguish the braid from its mirror image $\sigma_1\sigma_2$, which has the same permutation. The control gives the trivial braid, whose closure is a three-component unlink. At $dt=0.15$ the Odra data give $\sigma_2^{-1}$, a transposition, and two loops give a Hopf link with an unknot instead of the trefoil. Note that for three strands the Jones polynomial is classically easy, and here we use it to show that the measured output is an element of the braid group and not only a permutation. The robustness checks above do not include a bootstrap of the word.

\begin{table*}[t]\centering\small
\caption{Braid words read from the reconstructed eigenvalues and Jones polynomials of their closures (one loop and two loops), measured and ideal. Words are given up to conjugation, for the orientation of $\theta$ used in the main text and the sign of crossings defined in Section~S13.}
\label{smtab:jones}
\begin{tabular}{lccccc}
\hline
configuration & word (measured) & word (ideal) & $V$, one loop & $V$, two loops & $V$, two loops (ideal)\\\hline
Odra, target, $dt=0.5$ & $\sigma_{1}^{-1}\sigma_{2}^{-1}$ & $\sigma_{1}^{-1}\sigma_{2}^{-1}$ & $1$ & $-t^{-4}+t^{-3}+t^{-1}$ & $-t^{-4}+t^{-3}+t^{-1}$\\
Odra, control, $dt=0.5$ & trivial & trivial & $t^{-1}+2+t$ & $t^{-1}+2+t$ & $t^{-1}+2+t$\\
Odra, target, $dt=0.15$ & $\sigma_{2}^{-1}$ & $\sigma_{1}^{-1}\sigma_{2}^{-1}$ & $-t^{-1/2}-t^{1/2}$ & $t^{-3}+t^{-2}+t^{-1}+1$ & $-t^{-4}+t^{-3}+t^{-1}$\\
Aachen run 1, target, pooled & $\sigma_{1}^{-1}\sigma_{2}^{-1}$ & $\sigma_{1}^{-1}\sigma_{2}^{-1}$ & $1$ & $-t^{-4}+t^{-3}+t^{-1}$ & $-t^{-4}+t^{-3}+t^{-1}$\\
Aachen run 1, control, pooled & trivial & trivial & $t^{-1}+2+t$ & $t^{-1}+2+t$ & $t^{-1}+2+t$\\
\hline
\end{tabular}
\end{table*}

\section{Competing return path on Odra}

\label{sm:v7}
\begin{figure*}[t]
\centering
\includegraphics[width=\linewidth]{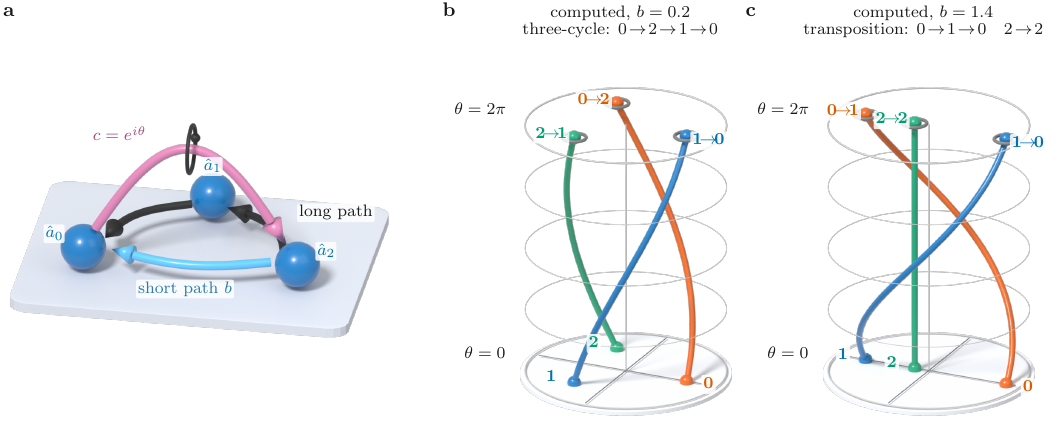}
\caption{A competing return path selects the braid of one loop (theory). (a)~Three-mode network: one-way cascade $\hat a_2\to\hat a_1\to\hat a_0$ (long return path), link $\hat a_2\to\hat a_0$ of amplitude $b$ (short return path) and the swept link $c=e^{i\theta}$. (b,c)~Computed eigenvalues of the continuous model (common shift removed), drawn as in Fig.~1b of the main text: the same loop gives the three-cycle at $b=0.2$ and a transposition with a fixed point at $b=1.4$. The measured classes are in Table~\ref{smtab:v7}.}
\label{smfig:v7}
\end{figure*}

\textbf{Idea.} With a single return path the loop braids all three modes for every $|c|$, while a second return path changes this. We add a link $2\to0$ of amplitude $b$, so that the swept link $0\to2$, $c=e^{i\theta}$, closes a cycle of length two through $b$ and a cycle of length three through the cascade $2\to1\to0$. When the long path dominates ($b=0.2$) the loop braids all three frequencies into a three-cycle. When the short path dominates ($b=1.4$) the same loop exchanges two frequencies and returns the third to itself, a transposition (figure~\ref{smfig:v7}). The two values lie on opposite sides of the type change, both in the exact one-step maps of the circuit at $dt=0.5$ and in the continuous model, where the type changes at $b\approx0.81$ and $b\approx1.17$, respectively. Each link also damps its two modes by $g/2$, so the link $b$ raises the damping of modes 0 and 2 relative to mode 1. Without this imbalance the type would change only at $b=(27/4)^{1/3}\approx1.89$, so that $b=1.4$ would still give the three-cycle. The class is therefore selected by the link amplitude together with the loss that the link brings.

\textbf{Circuit and analysis.} \emph{Circuit:} three qubits for the modes and two ancillas. The links are $0\to2$ ($c=e^{i\theta}$, swept), $2\to0$ ($b=0.2$ or $1.4$), $2\to1$ and $1\to0$ (amplitude 1). Each link is a coherent hop followed by a collision, and the third and fourth collisions reuse the two ancillas after a reset. This gives 41 CZ gates and 2 resets per circuit, about 6.7~$\mu$s on Odra. \emph{Compilation:} $b$ changes only single-qubit angles in the gates of the $2\to0$ link, so with a fixed transpiler seed the compiled skeleton is the same for both values of $b$. The script checks this at start-up. \emph{Settings:} $dt=0.5$, 19 phases $\times$ 18 settings $\times$ $1.5\times10^4$ shots, for two values of $b$, each measured with and without DD in alternation, $b=1.4$ first. \emph{Correction of mode damping:} in the noise model the raw class at $b=0.2$ depends on the routing on the star (the transpiler seed), while it does not after a correction of the mode-dependent damping. We therefore use the run at $b=1.4$, analysed without correction, to estimate three real diagonal offsets, i.e., the extra damping of each mode with the uniform part removed. They are then applied to the run at $b=0.2$ with the same DD setting and re-estimated in every bootstrap resample. \emph{Success criterion (fixed before the run):} with DD, the three-cycle at $b=0.2$ and the transposition at $b=1.4$, each with a bootstrap frequency of at least 0.95 and above the shuffled-phase null. \emph{Prediction:} the noise model of the main text (deposited file \texttt{prediction\_v7.json} for four transpiler seeds and $\rho=1$ to 3), with XX echoes in every idle window that fits them (32 pulses per circuit) and $T_2^{\rm echo}=\rho\,T_2^{\rm Ramsey}$ during protected idling. At $\rho=2$ the model meets the criterion for the transpiler seed used in the run, with the three-cycle at $b=0.2$ in 1.00 and the transposition at $b=1.4$ in 0.96 of resamples, although averaged over four seeds the transposition reaches only 0.91. At $\rho=1.5$ the transposition reaches 0.94 and misses the threshold. Without DD the model gives the transposition at $b=1.4$ in only 0.62 of resamples.

\textbf{Results.} The run took place on 8 November 2026 from 12:43 to 15:09, directly after the DD run of the main text, with the modes on QB3, QB5 and QB1 and the ancillas on QB4 and QB2 (all four blocks in Table~\ref{smtab:v7}). With DD the loop at $b=0.2$ gave the three-cycle in 94\% of resamples, at the edge of our threshold of 0.95. At $b=1.4$ it gave the identity instead of the transposition, both with and without DD, and without DD also the three-cycle at $b=0.2$ was lost. We did not observe the switch between the two classes on Odra. DD again lowered the amplitude scale $s$, as in the run of the main text.

\textbf{Interpretation.} We made this analysis after the run. The braid comes from the phase $e^{i\theta}$ that the swept link $0\to2$ picks up along the loop, so the measured matrix element $[e^{M\,dt}]_{20}(\theta)$ of the one-step map should wind once about zero per orbit. We measure how much of this winding survives by the weight $w_1$ of its first Fourier component (main-text Methods). In all failed blocks $w_1$ is below 0.5, compared with 0.98 in the ideal circuit and 0.86 in the block with the three-cycle (Table~\ref{smtab:v7}). In the DD run of the main text the same weight was 0.70 for the successful target and 0.34 for the failed one, and there DD lowered it, while here it raised it at $b=0.2$. At $b=1.4$ the measured mode frequencies are also shifted so far that one eigenvalue $\mu$ of the one-step map reaches $|\arg\mu|\approx3.1$, while in the ideal circuit all phases stay below 0.57. Near $|\arg\mu|=\pi$ the matrix logarithm jumps by $2\pi i/dt$, and the tracking loses this eigenvalue. In our view a repetition needs smaller frequency errors on the mode qubits. A smaller step would move the eigenvalues away from the cut, but it would also amplify the noise of the reconstruction as $1/dt$ (main text). Code: \texttt{code/analysis\_v6v7\_2026-11-09}.

\begin{table*}[t]\centering\small
\caption{Competing return path on Odra (8 November 2026, $dt=0.5$, 19 phases, 500 resamples). Intended class: three-cycle at $b=0.2$, transposition at $b=1.4$. Main analysis (fixed before the run): corrected at $b=0.2$, raw at $b=1.4$. The other analysis is raw at $b=0.2$ and self-corrected at $b=1.4$. Success criterion: the intended class with DD at both values of $b$, with a frequency of at least 0.95 and above the shuffled null. For the first row an independent bootstrap with $10^4$ resamples (K.\'S.) gives 0.950. Prediction: noise model at $\rho=2$. $w_1$: weight of the first Fourier component of $[e^{M\,dt}]_{20}(\theta)$, 0.98 in the ideal circuit.}
\label{smtab:v7}
\begin{tabular}{lcccccccc}
\hline
$b$ & DD & point class & intended, main (95\% interval) & intended, other & shuffled null & prediction & $s$ & $w_1$\\\hline
0.2 & on & three-cycle & 0.944 (0.920--0.961) & 0.998 & 0.350 & 1.00 & 0.235 & 0.86\\
0.2 & off & transposition & 0.170 (0.140--0.205) & 0.000 & 0.138 & 0.96 & 0.290 & 0.28\\
1.4 & on & identity & 0.314 (0.275--0.356) & 0.352 & 0.512 & 0.96 & 0.179 & 0.47\\
1.4 & off & identity & 0.196 (0.164--0.233) & 0.692 & 0.522 & 0.62 & 0.235 & 0.23\\\hline
\end{tabular}
\end{table*}

\section{Device model of Odra}

\label{sm:zz}
\textbf{Model.} We simulate the compiled circuits of the repeat of 8 November (32 CZ gates, one mid-circuit reset, modes on QB3, QB4 and QB1, ancillas on QB5 and QB2) as density matrices, with the gates scheduled as late as possible and the measurements at the end. Each qubit relaxes with its calibrated $T_1$, and dephases at the rate $1/T_2^{\rm e}+\kappa\,(1/T_2^{*}-1/T_2^{\rm e})$, between the echo and the Ramsey value. Gate and read-out errors come from the calibration of that day. The reset is a measurement followed by a conditional $X$, with the calibrated assignment and non-demolition errors, so it returns an excited ancilla to $|0\rangle$ with probability 0.86 (QB2) and 0.88 (QB5); a direct test on QB3 on 7 December 2026 gives 0.91. The ancillas are three-level systems, but a leakage channel in the CZ gate does not improve the fit (leakage below about $10^{-4}$ per gate). A Ramsey measurement on Odra on 7 December 2026 (the four neighbours in parallel, QB3 in $|0\rangle$ or $|1\rangle$, delays up to 3~$\mu$s, $4.2\times10^4$ shots) gives an idle $ZZ$ of $-1\pm4$, $-5\pm6$, $-7\pm3$ and $-2\pm5$~kHz for QB1, QB2, QB4 and QB5, so we set the idle $ZZ$ to zero and attach the coherent errors to the CZ gates. After each CZ between QB3 and a neighbour $j$ the state acquires the phase
\begin{equation}
\exp[-i(\phi_j n_3n_j+\chi_{j3}n_3+\chi_{jj}n_j+\sum_{k\neq j}(\psi_k n_3n_k+\xi_k n_k))],
\end{equation}
where $n_q$ is the excitation number of qubit $q$. Here $\phi_j$ is the conditional-phase error of the gate, $\chi$ are local phases of its two qubits, which may differ between gates, and $\psi_k$ and $\xi_k$ are conditional and local phases collected by the other neighbours. In idle intervals every qubit has a static detuning.

\textbf{Fit.} We fit the 20 phases and the five detunings by maximum likelihood to the $1.03\times10^7$ shots of the target and control without DD, at all 19 phases, with the circuits compiled by the same transpiler version as in the run and with gradients from automatic differentiation of the simulation. The dephasing parameter $\kappa=0.004$ comes from an earlier fit with an idle $ZZ$, i.e.\ the qubits dephase at the echo rate. The best of three starting points gives conditional-phase errors of $-0.84$ and $-0.68$~rad for the gates with the ancillas QB2 and QB5 and below 0.07~rad for QB1 and QB4, local phases up to 0.39~rad and phases of the other neighbours up to 0.20~rad, while the detunings lie between $-34$ and $+94$~kHz. The other two starts end lower by $4.0\times10^3$ in log-likelihood, with errors of 0.6--0.8~rad on at least one ancilla gate but a different sign or split between QB2 and QB5, so only the size of these errors is determined. The large phases of the ancilla gates may also absorb errors of the mid-circuit reset and readout of the ancillas. The model raises the log-likelihood by $5.8\times10^4$ with respect to the same model without coherent phases and by $2.5\times10^4$ with respect to a static $ZZ$ in idle time (fitted 0.05--0.28~MHz, excluded by the Ramsey test), and the log-likelihood per shot ($-2.77$) shows that it is still incomplete.

\textbf{Reconstruction from the model.} Table~\ref{smtab:zz} compares the analysis of the main text applied to the measured counts and to the exact probabilities of the model, of the model with a static $ZZ$ in idle time and of the model without coherent phases. All return both classes. The model reproduces the eigenvalue displacement of the target (mean $0.85\,\varepsilon$ and maximum $1.06\,\varepsilon$, against $0.79\,\varepsilon$ and $1.14\,\varepsilon$ measured). Like the measured maximum, it exceeds $\delta_{\min}/2=0.87\,\varepsilon$, so this bound is sufficient but not necessary, and noise of this size and structure still leaves the class unchanged. The braid of the model has the orientation of the measured one, with every eigenvalue turning by about a third of a turn around their mean. Its permutation reads $(2\,0\,1)$ only because two of its eigenvalues have nearly equal imaginary parts at $\theta_0$, which interchanges their labels. The gate phases shift the frequencies of modes 1 and 2 by $+0.73$ and $-0.63\,\varepsilon$, against $+1.23$ and $-0.63\,\varepsilon$ in the data, and mode~0 by only $-0.10\,\varepsilon$, against $-0.59\,\varepsilon$. For the control the shifts agree to within $0.2\,\varepsilon$. The model halves the gap of the shuffled null (0.30 against 0.15 measured, and 0.49 with an idle $ZZ$), and the remaining difference comes mainly from the missing shift of mode~0, i.e.\ from errors outside the model.

\begin{table}[t]\centering\small
\caption{Measured counts of 8 November without DD and the device model at $dt=0.5$ (point estimates): gate phases (model), static $ZZ$ in idle time instead (idle $ZZ$), no coherent phases. $s$ per mode: rows of the one-step map; error: relative traceless error of the drift; displacement: mean and maximum over phases, in units of $\varepsilon$ ($\delta_{\min}/2=0.87\,\varepsilon$ for the target); null: fraction of three-cycles among 2000 shuffled phase orders.}
\label{smtab:zz}
\begin{tabular}{llcccc}
\hline
 & & $s$ per mode & error & displacement & null\\\hline
target & data & 0.31, 0.24, 0.27 & 1.23 & 0.79, 1.14 & 0.15\\
 & model & 0.34, 0.26, 0.20 & 1.06 & 0.85, 1.06 & 0.30\\
 & idle $ZZ$ & 0.34, 0.25, 0.22 & 0.94 & 0.69, 0.75 & 0.49\\
 & no phases & 0.31, 0.30, 0.23 & 0.73 & 0.63, 0.72 & 0.38\\
control & data & 0.23, 0.27, 0.27 & 0.76 & 1.36, 1.75 & 0.00\\
 & model & 0.27, 0.24, 0.17 & 0.65 & 1.14, 1.35 & 0.00\\
 & idle $ZZ$ & 0.28, 0.22, 0.18 & 0.66 & 1.59, 1.86 & 0.00\\
 & no phases & 0.29, 0.29, 0.18 & 0.53 & 1.17, 1.29 & 0.00\\\hline
\end{tabular}
\end{table}

\section{All copies on \texttt{ibm\_aachen} and the permutation test at $t=0.5$}
\label{sm:kopie}
Table~\ref{smtab:kopie} lists every copy measured on \texttt{ibm\_aachen}, i.e., in run 1 (3 October 2026), in run 2 (4 October 2026) and in the session of 7 December 2026, without the fault criterion of the main text. For each copy we give its configuration and step $dt$, the six physical qubits of its patch, the probability that the second ancilla (logical qubit 4) reads $1$, averaged over 16 settings and phases, the amplitude scale $s$, i.e., the mean over the phases of the projection of the measured one-step map on the ideal one, the class of the point estimate and the bootstrap frequency of the intended class of the single copy. The two copies marked with an asterisk are those identified as faulty in the main text, since their second ancilla reads $1$ with probability above 0.5. All other copies enter the pooled results, including the degraded copy on qubits 1 to 6 in run 2.

At $t=0.5$ we also asked whether the measured order of the phases matters. In a permutation test the statistic is the bootstrap frequency of the three-cycle (200 resamples) when the eigenvalues are tracked in a fixed order of the phases. For the pooled counts of the three copies it equals 0.96 in the measured order. We repeated the same analysis for 1000 random orders of the phases. Their frequencies have a mean of 0.43 and a 95th percentile of 0.71, and the largest of them is 0.93, so no random order reaches the measured value and $p=1/1001\approx0.001$. The same test for the three copies taken separately gives 0.89, 0.78 and 0.49 in the measured order (200 resamples each, hence the small differences from Table~\ref{smtab:kopie}), and the random orders reach these values in 0, 0 and 3 of the 1000 cases, i.e., $p=0.001$, $0.001$ and $0.004$. Note that 26\% of the random orders still give the three-cycle in most resamples, which is the bias of the tracking discussed in the main text, but none of them gives it as often as the measured order.

\begin{table*}[t]\centering\footnotesize\setlength{\tabcolsep}{4pt}
\caption{All copies on \texttt{ibm\_aachen}. Second ancilla: probability of reading $1$ (asterisk: above 0.5, faulty in the main text). $s$: amplitude scale. Class: point estimate. $P$: bootstrap frequency of the intended class of the single copy (three-cycle for the target and for $t=0.5$, identity for the control).}
\label{smtab:kopie}
\begin{tabular}{llclcccc}
\hline
run & configuration & $dt$ & physical qubits & second ancilla & $s$ & class & $P$\\\hline
run 1 (3 Oct) & target & 0.5 & 75, 74, 73, 72, 59, 55 & 0.10 & 0.86 & three-cycle & 0.95\\
run 1 (3 Oct) & target & 0.5 & 81, 80, 82, 83, 84, 85 & 0.11 & 0.86 & three-cycle & 0.92\\
run 1 (3 Oct) & target & 0.5 & 104, 105, 117, 106, 107, 97 & 0.11 & 0.85 & three-cycle & 0.96\\
run 1 (3 Oct) & control & 0.5 & 93, 94, 95, 99, 92, 91 & 0.16 & 0.76 & identity & 0.54\\
run 1 (3 Oct) & control & 0.5 & 139, 155, 154, 135, 153, 152 & 0.10 & 0.74 & transposition & 0.26\\
run 1 (3 Oct) & control & 0.5 & 26, 27, 25, 37, 24, 17 & 0.10 & 0.84 & identity & 0.55\\
run 1 (3 Oct) & control & 0.5 & 68, 69, 70, 78, 67, 66 & 0.14 & 0.75 & identity & 0.40\\
run 1 (3 Oct) & control & 0.5 & 12, 13, 14, 15, 11, 10 & 0.17 & 0.76 & identity & 0.83\\
run 1 (3 Oct) & control & 0.5 & 40, 41, 42, 43, 56, 63 & 0.71$^\ast$ & 0.05 & three-cycle & 0.18\\
run 1 (3 Oct) & control & 0.5 & 100, 101, 116, 121, 122, 123 & 0.13 & 0.76 & transposition & 0.53\\
run 1 (3 Oct) & control & 0.5 & 50, 49, 38, 29, 48, 47 & 0.12 & 0.72 & transposition & 0.29\\
run 1 (3 Oct) & target & 0.15 & 2, 1, 3, 4, 5, 6 & 0.09 & 0.79 & transposition & 0.29\\
run 1 (3 Oct) & target & 0.15 & 128, 127, 126, 129, 118, 109 & 0.93$^\ast$ & 0.06 & identity & 0.32\\
run 1 (3 Oct) & target & 0.3 & 35, 34, 33, 32, 39, 53 & 0.14 & 0.71 & three-cycle & 0.54\\
run 2 (4 Oct) & target & 0.5 & 75, 74, 73, 72, 59, 55 & 0.11 & 0.85 & three-cycle & 0.80\\
run 2 (4 Oct) & target & 0.5 & 81, 80, 82, 83, 84, 85 & 0.11 & 0.87 & three-cycle & 0.80\\
run 2 (4 Oct) & control & 0.5 & 104, 105, 117, 106, 107, 97 & 0.10 & 0.83 & identity & 0.47\\
run 2 (4 Oct) & control & 0.5 & 93, 94, 95, 99, 92, 91 & 0.10 & 0.84 & identity & 0.64\\
run 2 (4 Oct) & control & 0.5 & 139, 155, 154, 135, 153, 152 & 0.10 & 0.78 & identity & 0.30\\
run 2 (4 Oct) & control & 0.5 & 26, 27, 25, 37, 24, 17 & 0.10 & 0.81 & identity & 0.52\\
run 2 (4 Oct) & control & 0.5 & 68, 69, 70, 78, 67, 66 & 0.15 & 0.78 & identity & 0.53\\
run 2 (4 Oct) & control & 0.5 & 12, 13, 14, 15, 11, 10 & 0.18 & 0.73 & identity & 0.66\\
run 2 (4 Oct) & control & 0.5 & 100, 101, 116, 121, 122, 123 & 0.12 & 0.78 & identity & 0.42\\
run 2 (4 Oct) & control & 0.5 & 50, 49, 38, 29, 48, 47 & 0.13 & 0.71 & three-cycle & 0.24\\
run 2 (4 Oct) & control & 0.5 & 2, 1, 3, 4, 5, 6 & 0.42 & 0.41 & transposition & 0.32\\
run 2 (4 Oct) & control & 0.5 & 35, 34, 33, 32, 39, 53 & 0.15 & 0.75 & transposition & 0.20\\
run 2 (4 Oct) & target & 0.15 & 137, 147, 148, 149, 146, 145 & 0.00 & 0.63 & transposition & 0.12\\
7 Dec & control & 0.5 & 52, 53, 54, 55, 59, 75 & 0.11 & 0.81 & transposition & 0.47\\
7 Dec & target & 0.5 & 91, 98, 111, 112, 113, 114 & 0.10 & 0.85 & three-cycle & 0.97\\
7 Dec & $t=0.5$ & 0.5 & 61, 62, 63, 64, 65, 66 & 0.10 & 0.85 & three-cycle & 0.90\\
7 Dec & $t=0.5$ & 0.5 & 46, 47, 57, 48, 49, 38 & 0.11 & 0.82 & three-cycle & 0.72\\
7 Dec & $t=0.5$ & 0.5 & 68, 69, 78, 89, 88, 87 & 0.14 & 0.75 & three-cycle & 0.54\\
\hline
\end{tabular}
\end{table*}